\documentclass[a4paper,11pt]{article}
\pdfoutput=1
\usepackage{jheppub}
\usepackage[T1]{fontenc}
\usepackage{amsmath,amssymb}
\usepackage{microtype}
\usepackage[table]{xcolor}
\usepackage{placeins}

\title{Delayed soliton formation in fuzzy dark matter}

\author[a,c,d]{Wei-Ming Qin}
\author[a,b,*]{and Chen Sun\note[*]{Corresponding author.}}
\affiliation[a]{School of Fundamental Physics and Mathematical Sciences,
  Hangzhou Institute for Advanced Study, UCAS,
  Hangzhou 310024, China}
\affiliation[b]{International Centre for Theoretical Physics Asia-Pacific, Beijing / Hangzhou, China}
\affiliation[c]{University of Chinese Academy of Sciences, Beijing 100049, China}
\affiliation[d]{Institute of Theoretical Physics, Chinese Academy of Sciences,\\
  Beijing 100190, China}
\emailAdd{qinweiming25@mails.ucas.ac.cn}
\emailAdd{chen.sun@ucas.ac.cn}

\abstract{We study how the wave nature of multicomponent ultralight dark
matter (ULDM) affects gravitational observables through soliton formation.
Inter-species dynamical friction and diffusion have competing effects:
friction accelerates soliton formation, while diffusion delays it. We
verify both effects with numerical simulations. Using galaxy
rotation-curve data, we show that the resulting constraints on
multicomponent ULDM can differ substantially from those for a mixture of
ULDM and heavy cold dark matter.}

\begin{document}
\maketitle

Evidence for dark matter (DM) comes from various gravitational
observations~\cite{Clowe2006,Planck2018}. Yet, so far no nongravitational
interaction of DM has been established. A less encouraging possibility is
the so-called nightmare scenario, in which DM interacts only or mostly
through gravity. Even in this scenario, the wave features of DM allow us
to probe its imprints on gravitational
observables~\cite{Yu2024GravitationalDetection}, giving us hope to unveil
the particle nature of DM with existing data and near future observations.

The wave nature of ultralight dark matter (ULDM) can affect physics at galactic scales.
In particular, simulations show that it can form soliton cores:
coherent, self-gravitating Bose--Einstein condensates supported
against collapse by the field's gradient energy~\cite{Schive2014,Veltmaat2018}, also known as the quantum pressure.
As one of the most concrete predictions of the
usual single-species ULDM picture, soliton core profiles are sensitive to the particle mass, which in turn enables us to probe the mass spectrum of DM without relying on nongravitational
interactions. The soliton--halo relation links the core mass to
properties of its host halo~\cite{Schive2014}, eliminating the single degree of freedom of solitons. This fixes its size and profile. Kinetic studies
show how cores can form and grow from initially incoherent
waves~\cite{Levkov2018,Chan2022,Jain2023}. These results connect
microscopic particle properties to macroscopic observables, such as
rotation curves, which have been used to constrain
ULDM~\cite{BarBlasBlumSibiryakov2018,BarBlumSun2022}.

Beyond a single ULDM species, the axiverse, with its spectrum of light
axionlike fields, provides a natural setting for multiple coexisting
species~\cite{Arvanitaki2010}. Here we consider the regime in which
their interactions are dominated by gravity. Their relic abundances
can be calculated for a specified production history, such as
misalignment production through coherent oscillations of an initially
displaced field~\cite{MarshFerreira2010}.
We use the halo density fractions as inputs.
Multiple species can change both the structure and formation of scalar
condensates. Their equilibrium profiles and stability depend on the
particle masses, abundances, and any nongravitational
interactions~\cite{Eby2020,Guo2021,Glennon2023}. With gravity alone,
simulations have found both nested cores and cores dominated by one
species~\cite{Huang2023,Luu2024,vanDissel2024,Luu2025}, while kinetic
studies show that inter-species scattering modifies relaxation and
condensation times~\cite{Jain2023}. A remaining question is how these effects alter
constraints that rely on the prompt formation of a soliton.

In this work, we focus on soliton formation delayed or initially
suppressed by \textit{inter-species diffusion}. We assume two ULDM
species, each contributing a fraction of the total DM density.
We start from waves with different momenta and uncorrelated phases.
The interference in each species produces
$\mathcal O(1)$ density fluctuations on the de Broglie scale.
Their evolving gravitational potential gives successive random
velocity kicks to the other species, producing diffusion in velocity
space.

This gravitational diffusion prevents condensation
into long-wavelength, low-momentum modes. We estimate the initial
tendency toward condensation by tracking the growth of occupation
near zero momentum. Diffusion spreads occupation away from this
region, so rapid velocity redistribution need not imply rapid
soliton formation. Related gravitational heating of stellar systems
by interference fluctuations has been studied in ultrafaint dwarfs,
diffuse galaxies, and multifield
halos~\cite{DalalKravtsov2022,Gosenca2023,Yang2025Nube,Yang2026Multifield}.
Here we examine how these fluctuations affect the condensation of
another ULDM species.

We represent the interference fluctuations by effective granules,
or transient density clumps on the de Broglie scale. Their effective
masses are set by the mean density and the volume over which the
fluctuations are coherent. At fixed density and velocity dispersion,
lighter particles have longer de Broglie wavelengths and more massive
granules, therefore, provide more effective suppression of the other species' soliton formation. We use classical gravitational encounters
between these granules to estimate velocity diffusion. We also
estimate tidal heating of an existing soliton, where differences in
the gravitational force across the core excite its internal motion, to compute the soliton evaporation rate.

For condensation, the bath's gravitational response also matters.
A moving density fluctuation in one species induces a wake in the
other, whose gravitational pull acts back on the original fluctuation.
This reciprocal response supplies a dynamical friction term
that competes with diffusion in determining low-momentum growth.
We include both contributions in a wave kinetic description that
conserves the combined kinetic energy of the two species in scattering.
We note that, unlike the inter-species diffusion, the dynamical friction does not rely on the finite de Broglie wavelength. Therefore, it survives even if the coexisting DM component is a heavy particle such as WIMP.
In the analytic study, we first neglect the back reaction of solitons
on the bath and focus on the stage before a sizable soliton forms.
We then use numerical simulations to test the predicted formation time shift
and calibrate the $\mathcal O(1)$ factor that sets the absolute time scale.

We then examine its phenomenological implications. We highlight that the constraints that rely on the existence of a soliton at the center of galaxies can be significantly relaxed if the soliton does not form as predicted in the vanilla ULDM story. We take disk galaxy rotation curves from the SPARC data set~\cite{Lelli2016SPARC}. In selected fits to UGC01281 and UGC 4325, neither species reaches the mass predicted by the soliton--halo relation, although species 1 would do so without inter-species diffusion. The corresponding parameter regions depend on the particle-mass ratio and the adopted halo reconstruction.

Finally, Lyman-$\alpha$ forest measurements strongly disfavor a single
ULDM species near $10^{-22}\,\mathrm{eV}$ making up all of DM under
standard cosmological assumptions~\cite{Irsic2017,RogersPeiris2021}.
Galaxy rotation curves provide complementary bounds, assuming soliton
formation and the soliton--halo
relation~\cite{BarBlasBlumSibiryakov2018,BarBlumSun2022}.
These bounds require no nongravitational interaction of DM.
As we show, rotation-curve constraints on multicomponent ULDM can differ
substantially from those on a mixture of ULDM and heavy cold dark
matter (CDM).



\section{Dynamics of solitons, from birth to death}
\label{sec:dynamics}
\subsection{Condensation}
\label{sec:condensation}

Let us first consider the dynamics before the soliton forms. There are multiple time scales in the system. For usual estimates, these time scales tend to coincide with one another, yet, in the case of multiple ULDM particle species, they can differ drastically. 

Gravitational scattering changes the velocities of the ambient waves,
but rapid scattering need not imply rapid condensation. We distinguish
the time for accumulated velocity kicks to produce an order-one change in the
 (a) velocity dispersion, (b) the kinetic energy, and (c) the occupation at long wavelengths. This distinction concerns the observable being measured especially in the context of multi-particle dynamics.
\footnote{Note that, in the literature, various conventions are used based on the context: ``relaxation'' can refer more broadly to evolution
under both diffusion and drift, and is also used for the kinetic process
that produces a condensate~\cite{Chandrasekhar1943,Levkov2018,Jain2023}.}

Consider two nonrelativistic bosonic species, $i=1,2$, interacting only
through gravity. Their local mass densities are $\rho_i$, their particle
masses are $m_i$, and their initial velocity distributions are isotropic
Gaussians with a common one-dimensional dispersion $\sigma$. 
Unless explicitly stated otherwise, we choose $m_1>m_2$.
In what follows, we assume independent random phases initially, large occupation numbers, and 
the physical size of the region where the dynamics takes place, $L$, is much larger than both
coherence lengths, which are all easy to satisfy in realistic scenarios. 
 We also focus on the case where the kinetic evolution time scale, $T$, is much longer than the wave
correlation time $1/(m_i\sigma^2)$.
 We will use the quasiparticle language to 
understand the dynamics and compare it with derivations following different approaches, e.g. the Fokker-Planck
derivation. 

The quasiparticle picture represents density fluctuations by granules
with coherence lengths and effective masses
\begin{equation}
  \ell_i=\frac{1}{m_i\sigma},
  \qquad
  M_i=\pi^{3/2}\rho_i\ell_i^3.
  \label{eq:granules}
\end{equation}
Here $\ell_i$ is the reduced de Broglie length; the ordinary de Broglie
wavelength is $\lambda_{{\rm dB},i}=2\pi\ell_i$.
The coefficient in $M_i$ is the Maxwellian convention~\cite{BarOr2019}. 

\paragraph{Momentum transfer}
Let us start with the computation of velocity diffusion, which is the process that 
changes the velocity distribution. 

For a weak encounter with relative speed $u$ and impact parameter
$b$, a granule of species $j$ gives a species-$i$ granule a
velocity kick $|\Delta\boldsymbol v_i|\simeq2GM_j/(bu)$.
The point-mass derivation and its range of validity are given in
Appendix~\ref{app:gravitational-scattering}.
Let us first compute the time scale for the momentum of a particle 
to change by $\mathcal O(1)$. The changing rate can be characterized by the 
following velocity-diffusion coefficient. 
Integrating its square over the encounter rate
$\Delta t^{-1} \sim 2\pi b\,\mathrm db\,(\rho_j/M_j)u$
gives
\begin{equation}
  D_{i\leftarrow j}(u)
  \equiv\frac{\langle|\Delta\boldsymbol v_i|^2\rangle_{i\leftarrow j}}
  {\Delta t}
  =\frac{8\pi G^2\rho_jM_j}{u}\ln\Lambda_{ij}.
  \label{eq:diffusion-channel}
\end{equation}
Here $\ln\Lambda_{ij}$ is the Coulomb logarithm arising from the
impact-parameter integral $\int\mathrm db/b$. For point masses, we can use the 
UV cutoff where the weak-scattering approximation breaks, which happens at the large
angle scattering when $b = G(M_i + M_j)/u^2$. The corresponding leading-logarithmic is
given by $\Lambda_{ij}\simeq Lu^2/[G(M_i+M_j)]$.
Later, we will add the finite granule size and show how it modifies the short-distance cutoff.

Independent species contribute additively,
$D_i=\sum_j\langle D_{i\leftarrow j}(u)\rangle$, where the remaining
average is over relative velocities. We define the velocity-diffusion time by
\begin{equation}
  t_{{\rm diff},i}\equiv\frac{3\sigma^2}{D_i}
  \sim\frac{\sigma^6}
  {G^2\displaystyle\sum_j
  (\rho_j^2/m_j^3)\ln\Lambda_{ij}}.
  \label{eq:diffusion-time}
\end{equation}
The scaling on the right suppresses numerical velocity-average factors.
As will become clear, this is not necessarily the time scale for solitons to 
form. In some cases, this coincides with the condensation time scale, while generically they are not the same.
Notice that diffusion weighs each species
by $\rho_jM_j\propto\rho_j^2/m_j^3$.
Therefore, a light microscopic species can
dominate the kicks even at a subdominant mass density.

Point masses require a short-distance cutoff for large-angle scattering.
Real granules instead smooth the force below their coherence lengths.
For this estimate, we suppress species labels and represent the combined
smoothing in Eq.~\eqref{eq:finite-size-log} by a single effective
Gaussian wave-number width $\Delta k$, the inverse of the combined
de Broglie-scale spatial width.
The Coulomb logarithm becomes
\begin{equation}
  \ln\Lambda
  =\int_{1/L}^{\infty}\frac{\mathrm dk}{k}
  \exp\!\left[-\frac{k^2}{(\Delta k)^2}\right]
  =\ln(L\,\Delta k) + ...
  \label{eq:finite-size-log}
\end{equation}
This expression averages the force over both extended granules and
assumes $G(M_i+M_j)/u^2\ll\sqrt{\ell_i^2+\ell_j^2}\ll L$.
For a point tracer, only the source width $\ell_j$ enters instead.
At leading logarithmic order, finite size modifies the diffusion
estimate only through this logarithm.


\paragraph{Energy transfer}
The energy change is not invariant under Galilean transformations.
Therefore, the reference frame must be specified when computing an
energy-exchange time.
The accumulated squared kick is different from the signed change in
squared speed:
\begin{equation}
  \Delta(v_i^2)
  =2\boldsymbol v_i\cdot\Delta\boldsymbol v_i
  +|\Delta\boldsymbol v_i|^2.
  \label{eq:drift-versus-diffusion}
\end{equation}
While $\Delta \boldsymbol v_i$ is frame-independent, $\boldsymbol v_i$ is not.  After encounter averaging, the first term contains dynamical friction
and the second is diffusion. Their sum determines the kinetic-energy
change. An encounter can substantially redirect a velocity while
transferring little energy.

While condensation itself is directly related to the growth of low-momentum occupation, in the multi-component scenario the energy transfer turns out to be a good proxy, as we will show.
Let us first imagine $M_j \gg M_i$ and granule $j$ is at rest -- an assumption only for illustration purposes, which will be lifted in the following sections -- the
kinetic energy loss time is $t_{K,i\leftarrow j}\equiv u^2/|\mathrm d\langle v_i^2\rangle/\mathrm dt|$.
For comparison, $t_{{\rm diff},i\leftarrow j}=u^2/D_{i\leftarrow j}$
also uses $u^2$ for the characteristic change in squared speed. Energy and
momentum conservation give
\begin{equation}
  \Delta(v_i^2)=-\frac{M_i}{M_j}|\Delta\boldsymbol v_i|^2,
  \qquad
  \frac{t_{K,i\leftarrow j}}{t_{{\rm diff},i\leftarrow j}}
  =\frac{M_j}{M_i}
  =\frac{\rho_j}{\rho_i}\left(\frac{m_i}{m_j}\right)^3.
  \label{eq:stationary-bath-ratio}
\end{equation}
Scattering off much heavier
granules can thus randomize the incoming direction long before the
incoming particle loses appreciable energy, which is consistent with the intuition. Equal granule masses remove
this hierarchy, hence the two time scales are rarely distinguished in the literature.

As kinetic energy is frame dependent under Galilean transformations, we must specify the reference frame when computing
energy-loss time scales. In a halo, both species
move and the bath can supply energy. The effective quasiparticle velocity
distribution that reproduces fluctuation-induced diffusion is proportional
to the square of the wave velocity distribution. For a Maxwellian, this
gives a one-dimensional velocity dispersion
$\sigma/\sqrt{2}$~\cite{BarOr2019}.
Treating the granules as fixed-mass classical particles, we take
independent, isotropic Maxwellian velocities with zero mean in the
halo frame. With the common dispersion $\sigma/\sqrt2$ and a
velocity-independent Coulomb logarithm, the population-averaged
transfer at leading logarithmic order is
(Appendix~\ref{app:gravitational-scattering})
\begin{equation}
  \langle\dot K_{i\leftarrow j}\rangle
  =\frac{2\sqrt{2\pi}G^2\rho_jM_i\ln\Lambda_{ij}}{\sigma}
  (M_j-M_i),
  \qquad K_i=\frac12M_iv_i^2.
  \label{eq:granule-energy-transfer}
\end{equation}
Within this classical-granule model, inter-species encounters tend to
equalize the mean kinetic energies per granule,
$\langle K_i\rangle=\langle K_j\rangle$. For the assumed common
dispersion, $\langle K_i\rangle=3M_i\sigma^2/4$, so the heavier granules
initially have more kinetic energy and transfer energy to the lighter
ones. The velocity dispersions need not remain equal during this
exchange. This is a local equipartition tendency of the fixed-mass
particle model. We use the same
encounter cutoffs for the two exchange directions, so
$\ln\Lambda_{ij}=\ln\Lambda_{ji}$. Multiplying the rates per granule
by the respective granule number densities then gives
\begin{equation}
  \frac{\rho_i}{M_i}\langle\dot K_{i\leftarrow j}\rangle
  +\frac{\rho_j}{M_j}\langle\dot K_{j\leftarrow i}\rangle=0.
  \label{eq:pairwise-energy-conservation}
\end{equation}
Thus the approximate pairwise exchange preserves total kinetic energy:
the energy lost by one population is gained by the other.
This type of energy exchange between species can also drive mass segregation and
modify halo density profiles in two-component self-interacting
dark matter~\cite{Yang2025MassSegregation,Yang2026MassSegregationLensing}, although we note that
 the relaxation there is driven by nongravitational particle collisions.

Using $\langle K_i\rangle=3M_i\sigma^2/4$ in
Eq.~\eqref{eq:granule-energy-transfer} gives the signed fractional
kinetic-energy-loss rate in quasiparticle quantities and, after
substituting Eq.~\eqref{eq:granules}, in local densities and particle masses:
\begin{equation}
  \begin{aligned}
    \Gamma_{K,i\leftarrow j}^{\rm halo}
    \equiv-\frac{\langle\dot K_{i\leftarrow j}\rangle}{\langle K_i\rangle}
    &=\frac{8\sqrt{2}G^2m_j^3M_j\ln\Lambda_{ij}}{3\pi}
    (M_i-M_j)\\
    &=\frac{8\sqrt{2}\,\pi^2G^2\rho_j\ln\Lambda_{ij}}
    {3\sigma^6}
    \left(\frac{\rho_i}{m_i^3}-\frac{\rho_j}{m_j^3}\right).
  \end{aligned}
  \label{eq:halo-cooling-rate-local}
\end{equation}
Cooling requires
$\rho_i/m_i^3>\rho_j/m_j^3$ for the assumed common velocity dispersion. 
When the rate is positive, the corresponding halo-frame cooling time is
$t_{K,i\leftarrow j}^{\rm halo}=1/\Gamma_{K,i\leftarrow j}^{\rm halo}$.
The self contribution vanishes although diffusion remains nonzero.
This cooling time is an energy-exchange proxy within the classical-granule
model.

We note that redistribution of kinetic energy within a species can enhance its
low-momentum occupation without changing its total kinetic energy.
An enhanced central population can be balanced by a more energetic
tail. The total kinetic energy alone therefore does not determine
the growth of occupation near zero momentum.
Nevertheless, a direct relation follows if we approximate that the distribution remains Gaussian and
evolves only through its width. Let $\sigma_i(t)$ be its one-dimensional
velocity dispersion and $E_i(t)$ its mean kinetic energy per microscopic
particle. At fixed particle mass and number density, the occupation
at zero momentum satisfies
\begin{equation*}
  f_i(0,t)\propto\sigma_i(t)^{-3},
  \qquad
  E_i(t)\propto\sigma_i(t)^2,
\end{equation*}
so
\begin{equation*}
  \partial_t\ln f_i(0,t)
  =-\frac32\frac{\dot E_i(t)}{E_i(t)}.
\end{equation*}
Cooling therefore increases the central occupation within this
Gaussian approximation.
As we compute more carefully next, the positive term in the growth rate of long wave modes, described by $\partial_t\ln f_i(0,t)$, only differs from Eq.~\eqref{eq:halo-cooling-rate-local} by a factor of two in the first term under Gaussian initial condition. 


\paragraph{Low-momentum growth}
To estimate condensation itself, consider the occupation $f_i$ at
vanishing momentum and its initial logarithmic growth rate
$\Gamma_i=\left.\partial_t\ln f_i(0,t)\right|_{t=0}$.
The granules describe interference noise, but the bath also responds
to gravitational perturbations. Including this reciprocal response
with the noise gives a conserving wave collision operator. Its
diffusion term is weighted by the source occupation $f_j^2$, and its
polarization-friction term by the target occupation $f_i^2$.
Appendix~\ref{app:condensation-kinetics} derives both terms from the
Newtonian interaction and verifies pairwise energy conservation
\cite{BarOr2021}. This retains the classical wave statistics missing
from a gas of fixed-mass granules.

Normalize the dimensionless occupation by
$n_i=\int\mathrm d^3p\,f_i(\boldsymbol p)/(2\pi)^3=\rho_i/m_i$.
For the initial Gaussian,
$f_i(\boldsymbol v)=(2\pi)^{3/2}n_i
e^{-v^2/(2\sigma^2)}/(m_i^3\sigma^3)$, with
$f_i(\boldsymbol v)\equiv f_i(m_i\boldsymbol v)$,
the two contributions at zero velocity are
\begin{subequations}
 \label{eq:initial-condensation-contributions}
 \begin{align}
  \Gamma^{\rm fr}_{i\leftarrow j}
  &=\frac{16\pi^2G^2\ln\Lambda}{\sigma^6}
    \frac{m_jn_in_j}{m_i^2},
    \label{eq:initial-condensation-friction}\\
  \Gamma^{\rm diff}_{i\leftarrow j}
  &=-\frac{8\pi^2G^2\ln\Lambda}{\sigma^6}
    \frac{n_j^2}{m_j}.
    \label{eq:initial-condensation-diffusion}
 \end{align}
\end{subequations}
The relative factor of two follows from the response and diffusion
integrals, as shown in Eq.~\eqref{eq:wave-origin-contributions}.
Adding self and cross channels gives
\begin{equation}
  \begin{aligned}
    \Gamma_i
    &=\frac{8\pi^2G^2\ln\Lambda}{\sigma^6}
    \left[
    \frac{\rho_i^2}{m_i^3}
    +\frac{2\rho_i\rho_j}{m_i^3}
    -\frac{\rho_j^2}{m_j^3}
    \right],\qquad j\ne i,\\
    t_{{\rm cond},i}&\simeq\frac{\kappa}{\Gamma_i}
    \qquad \text{for } \Gamma_i>0.
  \end{aligned}
  \label{eq:initial-condensation-rate}
\end{equation}
The rate agrees with Ref.~\cite{Jain2023}.
A common Coulomb logarithm is assumed to isolate the mass and
density dependence. The three terms represent net self-condensation, inter-species
friction, and inter-species diffusion, respectively. Note that the self-condensation term already
combines self friction and diffusion. When $\Gamma_i>0$,
$\Gamma_i^{-1}$ characterizes the initial low-momentum growth time.
We focus on the mass, density, and velocity scaling suggested by this
estimate. The dimensionless prefactor $\kappa$ relates this time scale to
the measured soliton formation time. In
Section~\ref{sec:simulation-evidence}, we calibrate it to the mean
formation time of species 1 in simulation case P1
(see Sec.~\ref{sec:simulation-evidence}), obtaining
$\kappa\simeq3.17$.
We will use the same prefactor calibration across different physics cases.

For a single species, both estimates instead have the familiar scaling
\begin{equation}
  t_{\rm diff}\sim t_{\rm cond}
  \propto\frac{m^3\sigma^6}
  {G^2\rho^2\ln\Lambda}.
  \label{eq:single-species-scaling}
\end{equation}
This agrees parametrically with kinetic-condensation calculations~\cite{Levkov2018}.

In contrast, in the case of multiple ULDM species, the energy transfer proxy gives us good intuition to view the effects of the competing dynamical friction and the diffusion.
With different mass and density ratios, it allows the two particles' diffusion and condensation
time scales to separate substantially, both within the same particle species and across species.
The simulations in Section~\ref{sec:simulation-evidence} verify the delays in the positive-rate regime.
Equation~\eqref{eq:initial-condensation-rate} makes the separation from Eq.~\eqref{eq:diffusion-time} explicit: A second species increases diffusion and slows or halts the initial growth of the low-momentum modes in the first species. For species 1 the initial growth vanishes or reverses when
\begin{equation}
  \frac{\rho_2^2}{m_2^3}
  \geq\frac{\rho_1^2+2\rho_1\rho_2}{m_1^3}.
  \label{eq:condensation-suppression}
\end{equation}
Approaching cancellation from the growing side makes $t_{\rm cond}$ arbitrarily large while $t_{{\rm diff}}$ remains finite for particle 1. We will focus on this competing effect in Sec.~\ref{sec:grav-diffusion-wave-feature} and its phenomenological consequences in Sec.~\ref{sec:application}.

\subsection{Soliton evaporation}
\label{sec:evaporation}

While most of our focus is on the soliton's formation time, we briefly discuss the solitons' survivability for completeness. This can in turn affect the soliton size~\cite{Chan2022} when it first forms. We show that the classical picture with gravitational tidal effect is able to capture most of the effect.

\paragraph{Soliton excitation by tidal deformation. } Once a soliton has formed, its survival depends on energy deposited
into its \textit{internal} motion. Any tidal deformation moves the soliton away from its spherically symmetric ground state. It is equivalent to exciting the soliton, therefore, can be a contribution to the soliton's evaporation if we identify the ground state self-gravitating Bose-Einstein structure as the soliton. A more careful study of the soliton including its excited states will be pursued in the future.  

A spatially uniform gravitational kick moves
the center of mass without heating the soliton, while tidal acceleration
changes its internal motion. Throughout this subsection, the soliton
is made of species 1. Its mass is $M_{s,1}$ and its characteristic
radius is $R_{s,1}$; the final subscript identifies the constituent
species. This radius sets the separation and tidal cutoff in the
estimate below. The ambient species $j$ has granule mass $M_j$,
coherence length $\ell_j$, and halo density $\rho_j$, as in
Eq.~\eqref{eq:granules}.

For a simple estimate of tidal heating, let us replace the soliton by two equal point masses
$M_{s,1}/2$ separated by $R_{s,1}$. A pointlike granule of species $j$, passing
with speed $u$ relative to the soliton and impact parameter $b$, gives a relative velocity kick
of order $GM_jR_{s,1}/(ub^2)$. Averaging over the orientation of the pair,
the internal energy deposited in the impulse approximation is
\begin{equation}
  \Delta E_{1\leftarrow j}(b,u)
  =\frac{M_{s,1}}{8}\langle|\Delta\boldsymbol v_{\rm rel}|^2\rangle
  =\frac{G^2M_j^2M_{s,1}R_{s,1}^2}{3u^2b^4}.
  \label{eq:tidal-encounter-energy}
\end{equation}
Here $\Delta\boldsymbol v_{\rm rel}$ is the difference between the
kicks to the two masses, and $1\leftarrow j$ labels energy deposited
in the species-1 soliton by an ambient granule of species $j$.
This expression subtracts their common recoil
and assumes that the pair barely moves during the encounter.

The granule number density is $\rho_j/M_j$, so integrating over
the encounter rate gives
\begin{equation}
  \dot E_{1\leftarrow j}(u)
  \simeq\int_{R_{s,1}}^{\infty}2\pi b\,\mathrm db\,
  \frac{\rho_j}{M_j}u\,\Delta E_{1\leftarrow j}(b,u)
  =\frac{\pi G^2\rho_jM_jM_{s,1}}{3u}.
  \label{eq:tidal-heating-power}
\end{equation}
We use $b=R_{s,1}$ as the lower cutoff of the tidal estimate. The
integral is proportional to $\int\mathrm db/b^3$, so encounters near
this cutoff dominate and its order-one choice affects the coefficient.
Unlike the velocity diffusion in Eq.~\eqref{eq:diffusion-channel},
this tidal heating has no Coulomb logarithm.

Let $\epsilon_{s,1}>0$ be the energy per unit soliton mass required to
remove bound material. Assuming that all deposited internal energy
feeds evaporation gives $\dot M_{s,1}=-\sum_j\langle\dot E_{1\leftarrow j}\rangle/\epsilon_{s,1}$.
For a slowly moving soliton, the Maxwellian granules with dispersion
$\sigma/\sqrt{2}$ have $\langle1/u\rangle=2/(\sqrt{\pi}\sigma)$.
Using Eq.~\eqref{eq:granules}, the fractional mass-loss rate is then
\begin{equation}
  \Gamma_{{\rm evap},1}\equiv\frac{\dot M_{s,1}}{M_{s,1}}
  \simeq-\frac{2\pi^2G^2}{3\epsilon_{s,1}\sigma^4}
  \sum_{j=1}^{2}\frac{\rho_j^2}{m_j^3}.
  \label{eq:evaporation-point}
\end{equation}
Independent ambient species contribute additively, including a species
different from the soliton constituent. We write
$\Gamma_{{\rm evap},1\leftarrow j}$ for each bath's contribution, so
$\Gamma_{{\rm evap},1}=\sum_{j=1}^2\Gamma_{{\rm evap},1\leftarrow j}$.
It is immediately obvious from the estimated rate that a more tightly bound soliton (larger $\epsilon_{s,1}$ or bigger $M_{s,1}$)
evaporates slower in the same bath. Intuitively, this is because more compact solitons have smaller $R_{s,1}$, hence are less prone to tidal disruptions.
We note that, although the methodology is very different, the result we derive here is consistent with that of Ref.~\cite{Chan2022} in the single-species scenario, and extends to the multi-component case.

The pointlike approximation requires the granule to be smaller than
the encounter distance. To account for its finite size, we retain only encounters with
$b\geq\max(R_{s,1},\ell_j)$. Moving the lower end of the heating integral gives
\begin{equation}
  \Gamma_{{\rm evap},1}
  \simeq-\frac{2\pi^2G^2}{3\epsilon_{s,1}\sigma^4}
  \sum_{j=1}^{2}\frac{\rho_j^2}{m_j^3}
  \min\!\left(1,\frac{R_{s,1}^2}{\ell_j^2}\right).
  \label{eq:evaporation-finite-size}
\end{equation}
For $\ell_j\gg R_{s,1}$, the force is nearly uniform across the soliton.
The differential kick is smaller by $R_{s,1}/\ell_j$, and heating is suppressed by $(R_{s,1}/\ell_j)^2$.
If both ambient granules are large, Eq.~\eqref{eq:evaporation-finite-size}
reduces to
\begin{equation}
  \Gamma_{{\rm evap},1}
  \simeq-\frac{2\pi^2G^2R_{s,1}^2}{3\epsilon_{s,1}\sigma^2}
  \left(\frac{\rho_1^2}{m_1}+\frac{\rho_2^2}{m_2}\right).
  \label{eq:evaporation-large-granules}
\end{equation}
Thus finite size weakens the light-species enhancement from
$\rho_j^2/m_j^3$ to $\rho_j^2/m_j$. The cutoff applies separately to
each species, allowing one granule population to be smaller than the
soliton while the other is larger.

Two comparisons help interpret these estimates. With only species 1
present and $\ell_1\ll R_{s,1}$, the self-gravitating soliton scaling
$\epsilon_{s,1}\sim1/(m_1^2R_{s,1}^2)$ gives
$\Gamma_{{\rm evap},1}\propto-G^2\rho_1^2R_{s,1}^2/(m_1\sigma^4)$,
in agreement with the light-soliton evaporation scaling of
Ref.~\cite{Chan2022}. The coefficient depends on the soliton profile
and encounter model. Aside from that, notice that the pointlike result also shares the negative
sign and $\rho_j^2/m_j^3$ weight of the cross-diffusion term in
Eq.~\eqref{eq:initial-condensation-rate}. However, that term describes depletion
of unbound low-momentum waves, whereas the present rate describes
internal heating of an existing soliton. 

Lastly, these estimates require weak deflection and an encounter duration
$\max(R_{s,1},\ell_j)/u$ short compared with the soliton internal time
$(R_{s,1}^3/GM_{s,1})^{1/2}$. Slow encounters can be further suppressed by
adiabatic response, \textit{i.e.} the soliton follows the instantaneous ground state as the potential adjusts instead of being excited.

\paragraph{Soliton-halo relation}
We consider a soliton made of species 1, the heavier particle.
Condensation produces seeds, while evaporation removes those that
are too weakly bound to survive~\cite{Chan2022}. A more massive soliton
binds its material more tightly and evaporates more slowly. We estimate
the minimum surviving mass by balancing evaporation against the
long-wavelength growth rate $\Gamma_1/\kappa$, using the bath's
condensation time scale as a proxy for replenishing the seed.

First consider a single species, with $\rho_2=0$ and
$R_{s,1}\gtrsim\ell_1$, so the granules can be treated as pointlike.
The condensation and evaporation rates in
Eqs.~\eqref{eq:initial-condensation-rate} and
\eqref{eq:evaporation-point} share the factor $G^2\rho_1^2/m_1^3$.
Setting $|\Gamma_{{\rm evap},1}|=\Gamma_1/\kappa$ cancels this common
factor and leaves
\begin{equation}
  \frac{\epsilon_{s,1}}{\sigma^2}
  \simeq\frac{\kappa}{12\ln\Lambda}.
  \label{eq:single-species-survival-scale}
\end{equation}
At fixed $\kappa$ and $\ln\Lambda$, the binding energy per unit mass
is thus a fixed fraction of the halo's squared velocity dispersion.
Writing $\epsilon_{s,1}\sim\sigma_{s,1}^2$,
where $\sigma_{s,1}$ is the soliton's internal velocity scale, gives
$\sigma_{s,1}\propto\sigma$. The soliton scaling then gives
\begin{equation}
  M_{s,1}\sim\frac{\sigma_{s,1}}{Gm_1}
  \propto\frac{\sigma}{Gm_1}
  \propto m_1^{-1}M_h^{1/3},
  \label{eq:soliton-halo-mass-scaling}
\end{equation}
where the last step uses the halo virial scaling
$\sigma\propto M_h^{1/3}$ at fixed redshift. This recovers the usual
single-species soliton-halo scaling~\cite{Schive2014}; the encounter
model and soliton profile set its normalization.

Now let us show that the lighter species 2 does not change the soliton-halo relation significantly. Its large granules mostly accelerate
the soliton as a whole, with only a small differential force across
the core. For $m_2\ll m_1$, $\Gamma_1>0$, and
$\ell_1\lesssim R_{s,1}\ll\ell_2$, species 1 still dominates tidal
evaporation, as shown in Appendix~\ref{app:gravitational-scattering}.
The balance therefore reduces to
\begin{equation}
  \frac{\epsilon_{s,1}}{\sigma^2}
  \simeq\frac{\kappa}{12\ln\Lambda}
  \frac{\Gamma_1(\rho_2=0)}{\Gamma_1}.
  \label{eq:heavy-species-survival-scale}
\end{equation}
The numerator is the initial growth rate with species 2 removed at
fixed $\rho_1$ and $\sigma$; the denominator is the full signed rate
in Eq.~\eqref{eq:initial-condensation-rate}. If condensation is slower,
the soliton must be more tightly bound to survive. Since
$M_{s,1}\propto\sqrt{\epsilon_{s,1}}$ at fixed $m_1$, reducing $\Gamma_1$
by a factor of four raises the estimated survival mass by a factor
of two within this regime. At fixed composition, mass ratio, and
Coulomb logarithm, the rate ratio is fixed, so the $M_h^{1/3}$ scaling
is retained.

Finite size makes the direct heating correction from species 2 small:
positive growth requires
$\rho_2/\rho_1\lesssim(m_2/m_1)^{3/2}$, which limits its heating
contribution near $\sigma_{s,1}\sim\sigma$ to order $(m_2/m_1)^2$ of
the species-1 contribution.

\section{Soliton formation delayed by diffusion}
\label{sec:grav-diffusion-wave-feature}
In this section, we examine the response of each component to inter-species friction
and diffusion, using the Gaussian initial distributions and common
velocity dispersion of Section~\ref{sec:condensation}. With our mass
ordering $m_1>m_2$, species 2 is the lighter particle of the two ULDM species. We focus on the initial growth of long-wavelength
modes as a diagnostic of the approach to condensation.

\subsection{Delayed soliton formation}

\paragraph{Impact on the light species}
For species 2, the growth rate of long wavelength modes is
\begin{equation}
  \Gamma_2
  =\frac{8\pi^2G^2\ln\Lambda}{\sigma^6}
  \left[
  \frac{\rho_2^2}{m_2^3}
  +\frac{2\rho_2\rho_1}{m_2^3}
  -\frac{\rho_1^2}{m_1^3}
  \right].
  \label{eq:initial-condensation-rate-particle2}
\end{equation}

The inter-species contributions in
Eq.~\eqref{eq:initial-condensation-rate} are the positive friction
term $2\rho_1\rho_2/m_2^3$ and the negative diffusion term
$-\rho_1^2/m_1^3$. Increasing $m_1$ at fixed component densities
suppresses diffusion while leaving friction unchanged.

The formal limit $m_1\to\infty$ represents the smooth-CDM
approximation to a ULDM + CDM mixture: species 1 acts as CDM,
while species 2 remains ULDM. Stochastic scattering from the CDM
component is neglected in this limit as its granule sizes approach zero, but its gravitational response
still produces a density wake that exerts dynamical friction on
the ULDM granules. The surviving friction enhances the initial
low-momentum growth of species 2 by a factor $1+2\rho_1/\rho_2$
relative to self-scattering at the same ULDM density $\rho_2$.

For comparison, define
$\Gamma_{\mathrm{single}}(m,\rho)
=8\pi^2G^2\rho^2\ln\Lambda/(m^3\sigma^6)$ as the initial rate
of a single ULDM species of mass $m$ and density $\rho$, with the
same dispersion and Coulomb logarithm as the mixture. Normalizing
to the full dark-matter density $\rho_{\mathrm{DM}}=\rho_1+\rho_2$
gives
\begin{align}
  \frac{\Gamma_2(m_1\to\infty)}
  {\Gamma_{\mathrm{single}}(m_2,\rho_{\mathrm{DM}})}
  &=\frac{\rho_2^2+2\rho_1\rho_2}{\rho_{\mathrm{DM}}^2}
  =1-\left(\frac{\rho_1}{\rho_{\mathrm{DM}}}\right)^2,
  \label{eq:cdm-limit-rate-ratio}\\
  \frac{\Gamma_2(\rho_1\to0)}
  {\Gamma_{\mathrm{single}}(m_2,\rho_{\mathrm{DM}})}
  &=\left(\frac{\rho_2}{\rho_{\mathrm{DM}}}\right)^2.
  \label{eq:light-self-rate-ratio}
\end{align}
Here $\Gamma_2(\rho_1\to0)=\Gamma_{\mathrm{single}}(m_2,\rho_2)$
is the rate with species 1 removed with $\rho_2$ fixed.
The difference between the two normalized rates is
$2\rho_1\rho_2/\rho_{\mathrm{DM}}^2$, the surviving friction
contribution.

\begin{figure}[tbp]
  \centering
  \includegraphics[width=0.75\textwidth]{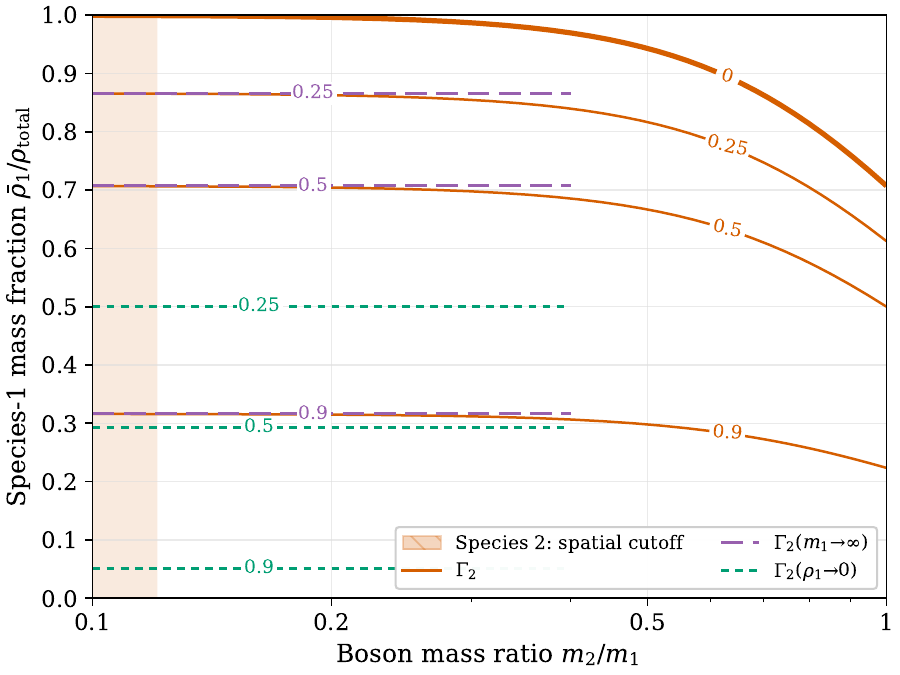}
  \caption{\textbf{Orange contours} show
  $\Gamma_2/\Gamma_{\mathrm{single}}(m_2,\rho_{\mathrm{DM}})$,
  where $\rho_{\mathrm{DM}}=\rho_1+\rho_2$ is the density used for
  species 2 in the single-species rate.
  Labels of the contour are the normalized rates.
  \textbf{Purple long-dashed} lines show the normalized rate in the CDM limit
  $m_1\to\infty$. \text{Green short-dashed} lines show the normalized rate
  with species 1 removed at fixed $\rho_2$.
  \textbf{Orange hatching} marks
  $\ln(m_2\sigma_2 L)<1$. Species 1 passes this
  spatial test throughout the plotted range.
  This illustrative spatial cutoff uses fixed
  $\sqrt{m_1m_2}=1.5\times10^{-22}\,\mathrm{eV}$,
  $\sigma_1=\sigma_2=100\,\mathrm{km\,s^{-1}}$, and
  $L=1\,\mathrm{kpc}$. Rates assume Gaussian initial distributions, equal
  dispersions, and a common Coulomb logarithm.}
  \label{fig:uldm-cdm-rates}
\end{figure}

Figure~\ref{fig:uldm-cdm-rates} shows
Eqs.~\eqref{eq:cdm-limit-rate-ratio} and
\eqref{eq:light-self-rate-ratio} as purple and green lines,
respectively, alongside the finite-mass result (orange contours).
For finite $m_1$, diffusion from species 1 lowers the rate below
the CDM limit and can offset the friction if the heavy component
is sufficiently dense.

\paragraph{Impact on the heavy species}
For species 1, 
\begin{equation}
  \Gamma_1
  =\frac{8\pi^2G^2\ln\Lambda}{\sigma^6}
  \left[
  \frac{\rho_1^2}{m_1^3}
  +\frac{2\rho_1\rho_2}{m_1^3}
  -\frac{\rho_2^2}{m_2^3}
  \right].
  \label{eq:initial-condensation-rate-particle1}
\end{equation}
The lighter component supplies the diffusion term
$-\rho_2^2/m_2^3$, which competes with the friction term
$2\rho_1\rho_2/m_1^3$ and self-condensation.
Because $m_2$ can be small, their stochastic scattering can be significant, resulting in a distinctive diffusion effect. 
At the common velocity dispersion, species 2 has a larger coherence
length, and its granules can have larger effective masses even at
a subdominant density. Their kicks strengthen momentum
redistribution in species 1. As $m_2$ decreases, the diffusion term
grows and can overwhelm the positive contributions for suitable
mass and density ratios, leading to a strong suppression of the growth of long-wavelength modes for particle 1, the heavy species. 

\begin{figure}[tbp]
  \centering
  \includegraphics[width=0.75\textwidth]{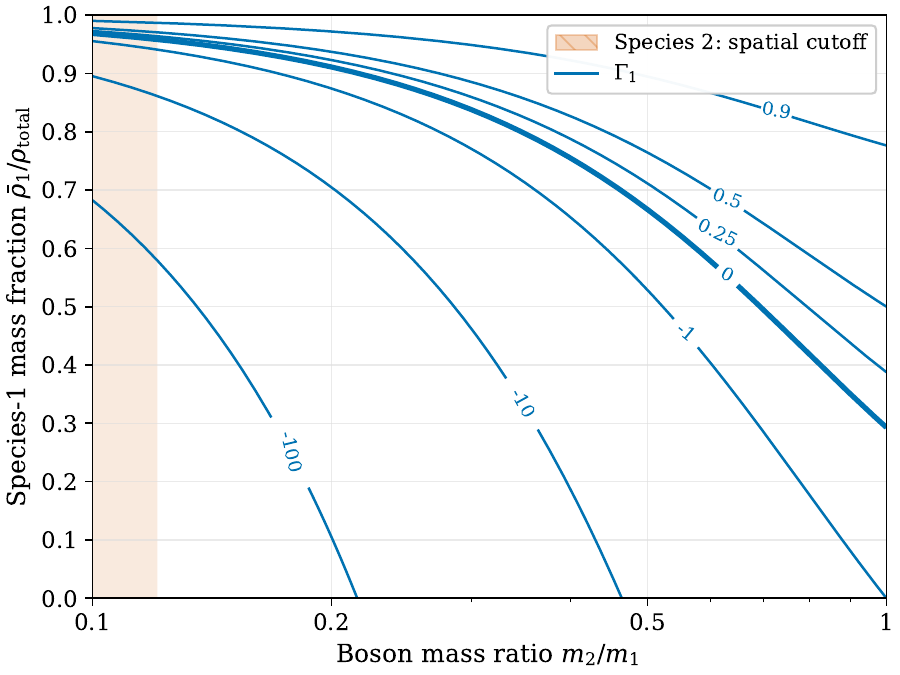}
  \caption{Blue contours show
  $\Gamma_1/\Gamma_{\mathrm{single}}(m_1,\rho_{\mathrm{DM}})$,
  with the full dark-matter density assigned to species 1 in the
  single-species rate $\Gamma_{\mathrm{single}}$. Labels give normalized rates; the thick contour
  marks zero. Negative rates denote initial low-momentum mode depletion.
  The shading,
  dimensional parameters, and assumptions
  are those of Fig.~\ref{fig:uldm-cdm-rates}.}
  \label{fig:uldm-uldm-gamma1-rates}
\end{figure}

Figure~\ref{fig:uldm-uldm-gamma1-rates} illustrates this competition
for the heavy species. A lighter ULDM component can shorten its
velocity-diffusion time while reducing its initial low-momentum
growth. When Eq.~\eqref{eq:condensation-suppression} is satisfied,
that growth vanishes or reverses. This suppresses the initial
buildup toward condensation.

\paragraph{Discussions}
We discuss two observations of the soliton condensation rate when a second ULDM species is present. 
\begin{itemize}
\item The comparison with a single-species ULDM halo can be made explicit for
both components. Rewriting
Eq.~\eqref{eq:initial-condensation-rate} in terms of the full density
$\rho_{\mathrm{DM}}=\rho_1+\rho_2$ gives
\begin{equation}
  \begin{aligned}
    \frac{\Gamma_1}
    {\Gamma_{\mathrm{single}}(m_1,\rho_{\mathrm{DM}})}
    &=1-\left[1+\left(\frac{m_1}{m_2}\right)^3\right]
    \left(\frac{\rho_2}{\rho_{\mathrm{DM}}}\right)^2,\\
    \frac{\Gamma_2}
    {\Gamma_{\mathrm{single}}(m_2,\rho_{\mathrm{DM}})}
    &=1-\left[1+\left(\frac{m_2}{m_1}\right)^3\right]
    \left(\frac{\rho_1}{\rho_{\mathrm{DM}}}\right)^2.
  \end{aligned}
  \label{eq:normalized-initial-condensation-rates}
\end{equation}
For a genuine mixture, $\rho_1,\rho_2>0$, both ratios are strictly
below unity. Therefore, a second species always reduces the initial
low-momentum growth rate relative to the corresponding single-species
halo, unlike what Eq.~\eqref{eq:diffusion-time} suggests. When $\Gamma_i>0$, its inverse gives a longer initial growth
time; when $\Gamma_i\le0$, no positive growth time follows from
the initial rate. This effect would be missed if one relied on the naive estimate using the dynamical relaxation time scale, Eq.~\eqref{eq:diffusion-time}.

\item The two initial growth rates cannot both be negative. Adding
Eqs.~\eqref{eq:initial-condensation-rate-particle1} and
\eqref{eq:initial-condensation-rate-particle2}, the self-condensation
and cross-diffusion terms cancel, leaving
\begin{equation}
  \Gamma_1+\Gamma_2
  =\frac{16\pi^2G^2\rho_1\rho_2\ln\Lambda}{\sigma^6}
  \left(\frac{1}{m_1^3}+\frac{1}{m_2^3}\right)>0.
  \label{eq:positive-sum-initial-rates}
\end{equation}
Hence, if one species has a nonpositive
initial growth rate, the other must have a strictly positive rate. However, as we will show, both rates can stay small enough such that the formation of solitons is heavily suppressed within the age of the halo.
\end{itemize}

\subsection{Simulation evidence}
\label{sec:simulation-evidence}
We simulate the gravitational evolution of two nonrelativistic bosonic
fields in three spatial dimensions, following the development of
soliton-like cores from statistically homogeneous random-wave initial
conditions. The fields obey the coupled Schr\"odinger--Poisson equations
and interact through a common gravitational potential sourced by their
combined mass density. We evolve them in a periodic box with a dedicated
double-precision solver, using a Fourier spectral method and second-order
kick--drift--kick time integration. Short evolutions from identical
initial conditions agree with the public code
\textsc{Jaxion}~\cite{Mocz2026Jaxion} at the level of floating-point roundoff.

We test the delay by comparing the two-species mixtures
with the single species controls in Table~\ref{tab:simulation-cases}.
For each case, we evolve six independent initial phase realizations on a
$128^3$ grid with $\tilde L=24$ and $\Delta\tilde t=0.0125$.
The runs extend up to $\tilde t=2401.6$, $2928.8$, $3365.6$, and
$3866.4$ for B0, P1, P2, and P3, respectively.
Appendix~\ref{app:simulation-details} includes more details on the solver, initial
conditions, numerical checks, and uncertainty estimates.

\begin{figure}[t]
  \centering
  \includegraphics[width=\textwidth]{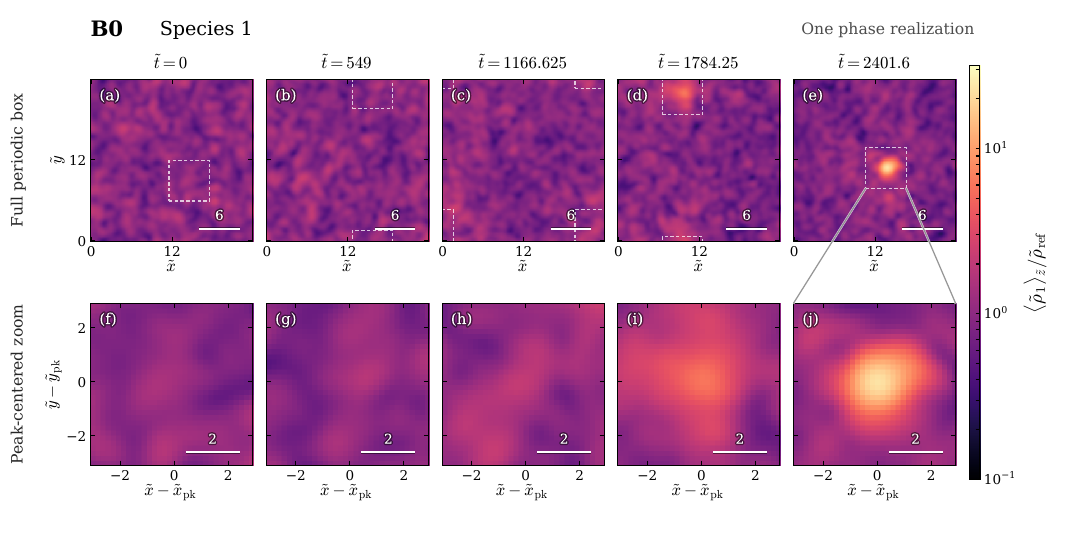}
  \caption{Single species simulation slices. This shows five density snapshots in the B0 run for the first phase
  realization (seed $20261001$). Colors show the density averaged
  along the line of sight,
  $\langle\tilde\rho_1\rangle_{\tilde z}/\tilde\rho_{\rm ref}$,
  with a common logarithmic scale at all ages. The top row retains
  the fixed coordinates of the full periodic box, $\tilde L=24$.
  Each bottom panel shows a six-unit neighborhood centered independently
  on the instantaneous three-dimensional density maximum, using periodic
  boundaries and the same line-of-sight averaging depth. Dashed squares
  identify the regions zoomed in below.
  }
  \label{fig:c0-snapshots}
\end{figure}

\begin{figure}[htbp]
  \centering
  \includegraphics[width=0.72\textwidth]{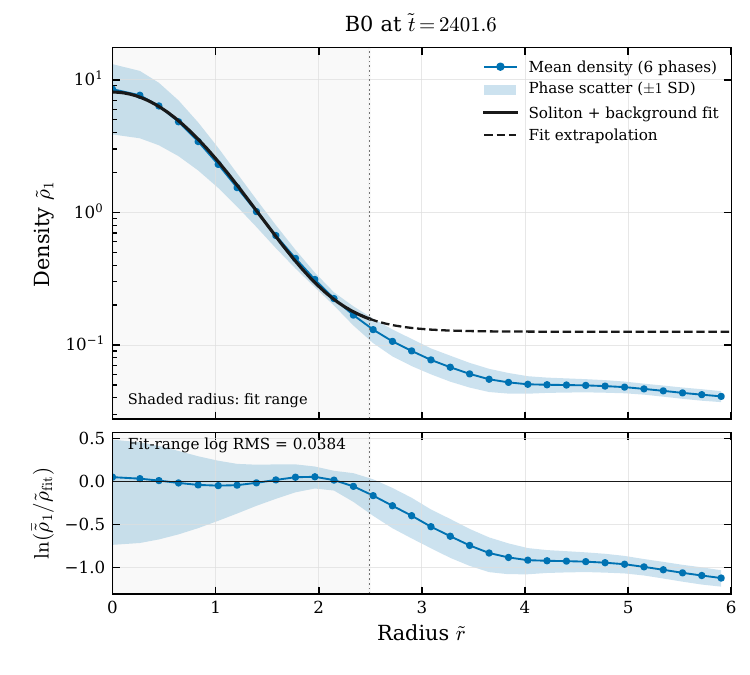}
  \caption{B0 density profile at the final age $\tilde t=2401.6$.
  The upper panel shows the mean of six phase realizations, each
  centered on its own density maximum; the blue band is one sample
  standard deviation across phases. The black curve fits
  Eq.~\eqref{eq:simulation-profile-fit}, with a solid line within the
  shaded fitting interval and a dashed extrapolation beyond it.
  The lower panel shows $\ln(\bar{\tilde\rho}_1/\tilde\rho_{{\rm fit},1})$
  and the same density band transformed into logarithmic residuals.
  The fit-range RMS is $0.0384$.
  This mean-profile fit illustrates the shape criterion. Formation
  requirements are evaluated separately for each realization.}
  \label{fig:c0-endpoint-profile}
\end{figure}

We adopt an operational procedure for identifying persistent
solitons, motivated by established profile and
scaling diagnostics for isolated solitons. The numerical acceptance thresholds, tracking
rules, and persistence requirements are all fixed in this work before checking all the results.
At each output, we fit the radial density around each species' own
density maximum.
We record soliton formation when all six of the following criteria are met:
\begin{itemize}
  \begin{samepage}
  \item The radial density is fitted to the approximate isolated-soliton
  profile~\cite{Schive2014} plus a constant background,
  \begin{equation}
    \tilde\rho_i(\tilde r)=
    \frac{\tilde\rho_{c,i}}
    {[1+0.091(\tilde r/\tilde r_{c,i})^2]^8}
    +\tilde\rho_{{\rm bg},i}.
    \label{eq:simulation-profile-fit}
  \end{equation}
  The core radius $\tilde r_{c,i}$, central density above background
  $\tilde\rho_{c,i}$, and background density $\tilde\rho_{{\rm bg},i}$
  are fitted independently. The fit must converge, with a
  root-mean-square residual below $0.3$ in natural logarithmic density.
  A related profile-based formation criterion, with a different fit
  model and error threshold, is used in
  Ref.~\cite{Blum2025}.
  Figure~\ref{fig:c0-endpoint-profile} illustrates the fitted profile
  and residual for B0 at the end of the run.
  \end{samepage}
  \item The core radius spans at least three grid cells,
  $\tilde r_{c,i}/\Delta\tilde x\geq3$.~\cite{Liu2023}
  \item The central density exceeds the fitted background by a factor
  greater than five, $\tilde\rho_{c,i}/\tilde\rho_{{\rm bg},i}>5$.
  \item The fitted density and radius satisfy, within a factor of two,
  the isolated-soliton normalization~\cite{Blum2025}:
  \begin{equation}
    0.5<\frac{\tilde\rho_{c,i}\tilde r_{c,i}^{\,4}
    \tilde m_i^2}{1.31^4}<2.
    \label{eq:simulation-formation-normalization}
  \end{equation}
  \item We follow the same moving density peak across saved outputs.
  We treat two successive maxima as the same peak only if their
  separation is at most twice the larger of the two fitted core radii.
  We use the shortest distance across the periodic boundaries, so a
  peak crossing a box boundary is still followed. The time between
  these outputs must not exceed $1.5$ times the scheduled output
  interval. These checks prevent a jump to another peak or a gap in
  the saved data from being counted as continuous survival of one core.
  Following and re-centering on a moving core are also used in
  Ref.~\cite{Liu2023}.
  \item The profile must survive long enough to exclude a brief density
  fluctuation.
  Starting at the first output that passes the preceding conditions,
  we require them to hold at every subsequent saved output. We first
  wait for at least five crossing times and an elapsed rescaled time
  $\Delta\tilde t=2$, whichever is larger. At the output where both limits are reached,
  a second waiting period begins: the profile must survive for at
  least five more crossing times and a further $\Delta\tilde t=5$, whichever is larger.
  The total uninterrupted duration must also be at least
  $10/(\tilde m_i\tilde\sigma_{\rm initial}^2)$, where
  $\tilde\sigma_{\rm initial}$ is the initial one-dimensional velocity
  dispersion. If any profile or peak-following condition fails, we
  discard the accumulated duration and crossing counts. We then repeat
  both waiting periods from the first acceptable profile after the break.

  As an important inner clock, the crossing time is then further defined as
  \begin{equation*}
    \tilde\tau_{{\rm cross},i}=
    [4\pi\tilde r_{c,i}^{\,3}/\tilde M_{{\rm enc},i}(<\tilde r_{c,i})]^{1/2}.
  \end{equation*}
  Here $\tilde M_{{\rm enc},i}(<\tilde r_{c,i})$ is the measured rescaled
  mass of species $i$ inside its fitted core radius, including its
  background. Since it
  changes as the core evolves, we count the time between each pair of
  successive outputs in units of the larger of their two crossing
  times, then add these contributions.
\end{itemize}
For each species $i$, we record the formation time
$\tilde t_{{\rm form},i}$ at the first output when all six requirements
are satisfied. The criteria identify a
persistent soliton-like density profile in each realization. An example
of the baseline run B0 with one initial phase realization is shown in
Fig.~\ref{fig:c0-snapshots} at five time slices. The final soliton profile
is shown in Fig.~\ref{fig:c0-endpoint-profile}.

\begin{table}[htbp]
  \centering
  \begin{tabular}{lrrrrrrr}
    \hline
    Case & $\bar{\tilde\rho}_1/\tilde\rho_{\rm ref}$ &
    $\bar{\tilde\rho}_2/\tilde\rho_{\rm ref}$ & $\tilde m_1$ & $\tilde m_2$ &
    $\tilde\Gamma_1^{-1}$ & $\tilde\Gamma_2^{-1}$ & $\ln\Lambda$ \\
    \hline
    \textbf{B0} & $1$   & $0$   & $1$ & ---    & $600$ & --- & $3.18$ \\
    \textbf{P1}  & $0.8$ & $0.2$ & $1$ & $0.8$  & $732$ & $1.02\times10^4$ & $2.95$ \\
    \textbf{P2} & $0.8$ & $0.2$ & $1$ & $0.66$ & $841$ & $1.13\times10^3$ & $2.76$ \\
    \textbf{P3} & $0.8$ & $0$   & $1$ & ---    & $938$ & --- & $3.18$ \\
    \hline
  \end{tabular}
  \caption{Simulation parameters and initial inverse growth rates.
  Densities are normalized to the fixed reference density
  $\tilde\rho_{\rm ref}$. Tildes denote the rescaled variables of
  Appendix~\ref{app:simulation-specs}; all cases use $\tilde L=24$, and all populated species have
  initial one-dimensional velocity dispersion $\tilde\sigma=1$.
  Inverse rates use Eq.~\eqref{eq:initial-condensation-rate} with the
  common-log prescription in Appendix~\ref{app:simulation-runs},
  rounded to three significant digits; they are growth clocks, not
  measured formation times. The calibrated estimates in
  Eq.~\eqref{eq:initial-condensation-rate} multiply these clocks by
  $\kappa$.
  A dash denotes an absent species.}
  \label{tab:simulation-cases}
\end{table}

We design four physics cases, each with six runs with different initial phase realizations. In Table~\ref{tab:simulation-cases} show the parameters: \textbf{B0} is the single species baseline, with
species 1 making up all DM. \textbf{P1} keeps the total density fixed but assigns
$80\%$ ($20\%$) to species 1 (species 2), respectively, with a fixed mass ratio. It tests  how much species-1 soliton formation is delayed relative to B0.
\textbf{P2} keeps the component densities but lowers
particle 2's mass, strengthening inter-species diffusion and testing
the predicted additional delay.
Lastly, \textbf{P3} removes species 2 from P1 while
keeping the species-1 density fixed at $80\%$ of its B0 value. This
removes both inter-species friction and diffusion, allowing their
combined effect to be distinguished from the effect of lowering the
species-1 density.

\begin{figure}[p]
  \centering
  \includegraphics[width=0.95\textwidth]{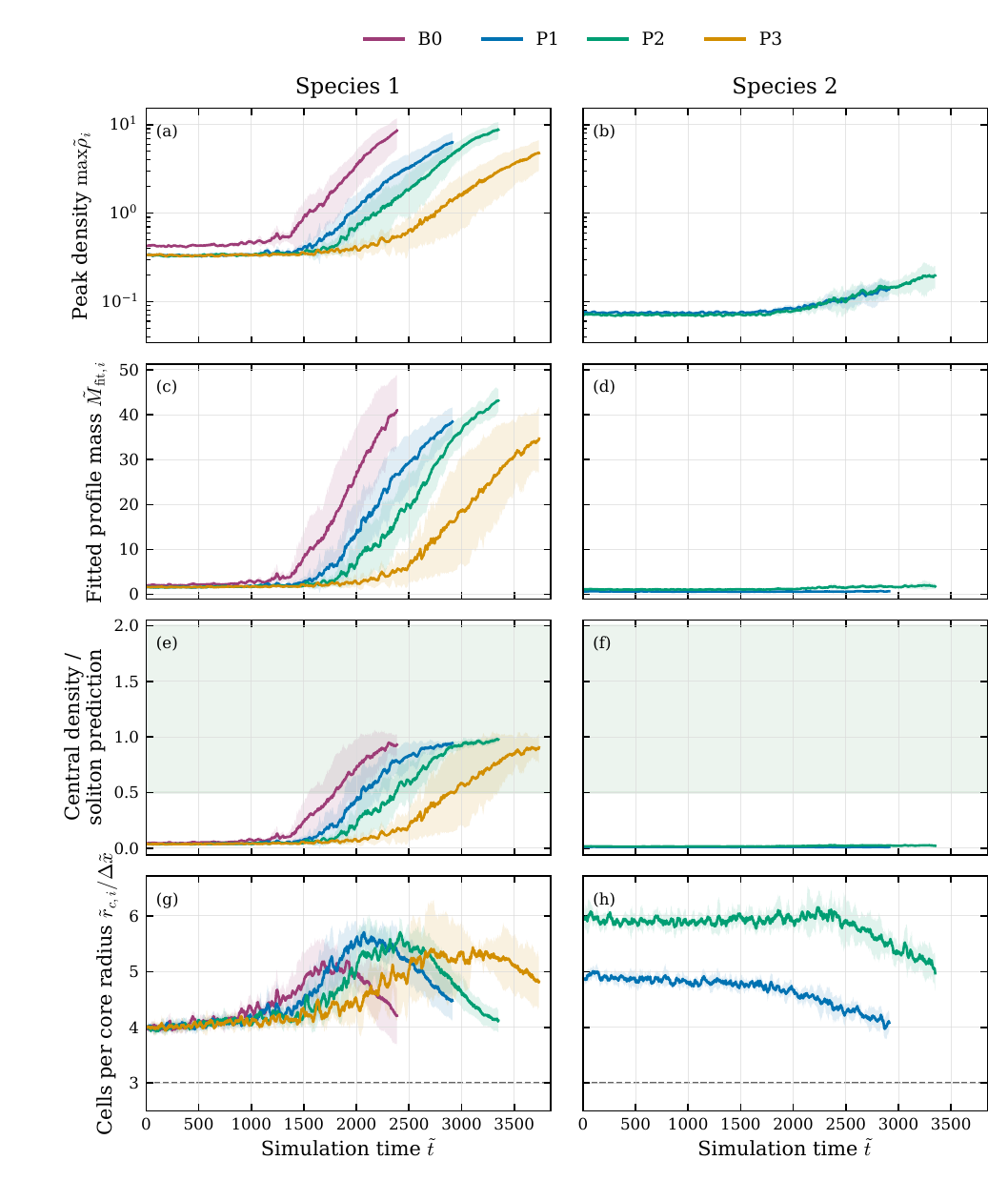}
  \caption{Complementary diagnostics of soliton development in B0, P1,
  P2, and P3. Columns follow each species about its own density maximum;
  species 2 is present only in P1 and P2. Rows show the peak density,
  fitted profile mass, central density divided by the isolated-soliton
  prediction at the same fitted radius, and cells per core radius.
  Curves are equal-weight means of six matched phase realizations after
  a centered 32-unit average within each phase; bands show one sample
  standard deviation across phases. All axes use the rescaled variables
  of Appendix~\ref{app:simulation-specs}. Each curve ends at the last
  age with complete smoothing windows in all six phases.
  The shaded range $0.5$--$2$ and dashed three-cell resolution
  threshold are two of the full detection requirements. The fitted
  mass is a profile estimator throughout the evolution and is not
  by itself evidence of a formed soliton.}
  \label{fig:simulation-growth}
\end{figure}

The simulation result is shown in Figure~\ref{fig:simulation-growth}. We trace the buildup of each soliton core.
The peak density and fitted mass track the central concentration.
We denote the mass inferred from the fitted profile of species $i$
by $\tilde M_{{\rm fit},i}$.
The density ratio in Eq.~\eqref{eq:simulation-formation-normalization}
tests whether the fitted density and radius approach the isolated
soliton scaling relation, and the last row shows how well the core radius is
resolved. We apply the six formation criteria to the individual
unsmoothed outputs.

\begin{figure}[htbp]
  \centering
  \includegraphics[width=0.95\textwidth]{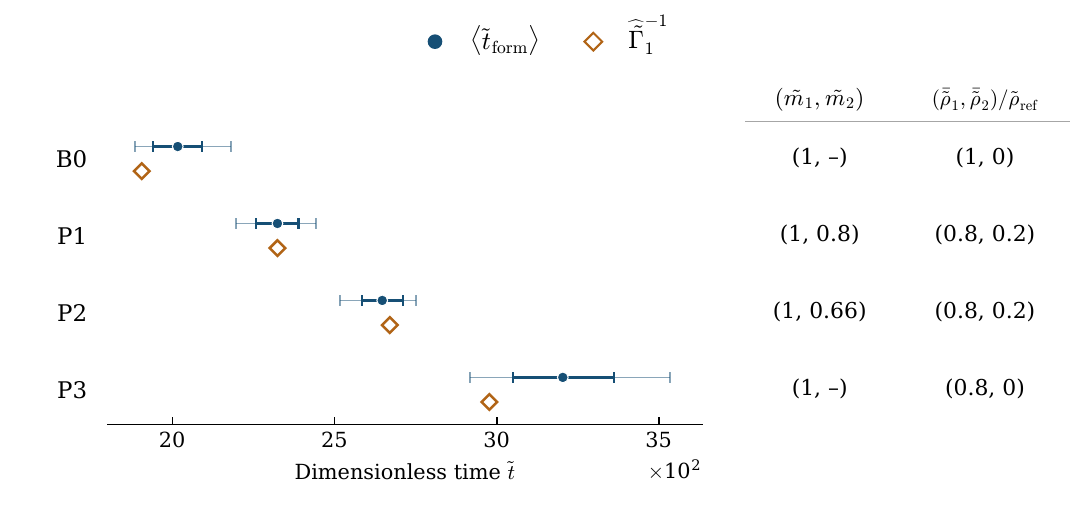}
  \caption{Species-1 soliton formation times and calibrated estimates.
  The table on the right lists the initial dimensionless masses and mean
  densities normalized to $\tilde\rho_{\rm ref}$; a dash denotes an absent species.
  Solid dots show the mean formation time across six realizations.
  Thick and thin bars show the $68\%$ and $95\%$ bootstrap intervals
  of the mean, respectively. Diamonds show the calibrated estimates
  $\widehat{\tilde{\Gamma}}_1^{-1}$ from Eq.~\eqref{eq:calibrated-formation-rate}.
  The horizontal axis shows dimensionless simulation time $\tilde t$
  with a $\times10^2$ multiplier.}
  \label{fig:simulation-delay}
\end{figure}

Species 1 meets the formation criteria in all six realizations of each
case. At the same total density, the mean
formation times in P1 and P2 are $15.2\%$ and $31.3\%$ later than in B0,
respectively.
We determine the normalization factor in Eq.~\eqref{eq:initial-condensation-rate}
from the mean formation time in P1:
\begin{equation}
  \kappa=\frac{\langle\tilde t_{{\rm form},1,\mathrm{P1}}\rangle}
  {\tilde\Gamma_{1,\mathrm{P1}}^{-1}}
  \simeq\frac{2.32\times10^3}{732}\simeq3.17.
  \label{eq:simulation-time-calibration}
\end{equation}
The $68\%$ phase bootstrap interval is $[3.09,3.26]$.
The calibration fixes the agreement in P1. The other cases test how
well the initial growth rate predicts changes in the formation time. We define the calibrated formation rate by
\begin{equation}
  \widehat{\Gamma}_i\equiv\frac{\Gamma_i}{\kappa},\qquad
  t_{{\rm cond},i}\simeq\widehat{\Gamma}_i^{-1}
  \quad\text{for }\widehat{\Gamma}_i>0.
  \label{eq:calibrated-formation-rate}
\end{equation}
In simulation units, $\widehat{\tilde{\Gamma}}_i=\tilde\Gamma_i/\kappa$.
The resulting estimates in Figure~\ref{fig:simulation-delay} reproduce
the formation-time ordering.
We see that the analytical expression thus captures the trend across cases, with a variation within $2\sigma$ of the numerical fluctuations due to the initial phase realization.

Now, let us highlight some physics in our result.

\begin{itemize}
\item \textbf{Diffusion} P1 and P2 differ only in the species-2 mass. At fixed Coulomb logarithm,
lowering $\tilde m_2$ strengthens cross diffusion as $\tilde m_2^{-3}$
while leaving the self-condensation and cross-friction terms unchanged.
Species 1 forms $13.9\%$ later in P2 than in P1, consistent with
the stronger diffusion.

\item \textbf{Dynamical friction} Reducing the density of the single species to $80\%$ of its B0 value
delays mean formation by $58.9\%$ in P3. At that same species-1 density,
adding species 2 in P1 or P2 advances formation relative to P3. This
agrees with the positive net inter-species contribution to $\Gamma_1$
in these two mixtures. The lower species-1 density thus delays
formation relative to B0 while the net effect of species 2
partly offsets that delay.
\end{itemize}

\section{Application and phenomenological implications}

\label{sec:application}

The formation delay induced by a second ULDM species can affect
constraints that assume the presence of a soliton. We examine this
inference using the SPARC rotation curves and the calibrated formation
rates.

While we mostly focus on the observable in rotation curves, such ULDM substructures can leave imprints in various other channels. To name a few examples, strong lensing provides complementary probes of dark matter cores
and substructure. The reconstructed subhalo profile in JVAS B1938+666
has been compared with fuzzy and self-interacting dark matter
models~\cite{Lei2025DenseCore}; quasar flux-ratio anomalies have
likewise been used to compare cold, self-interacting, and fuzzy
dark matter scenarios~\cite{Hou2026FluxRatios}; gamma-ray pulsar timing tests the oscillating potential of ULDM~\cite{Xia2023FermiPTA}. We note that the existence of parameter space where soliton formation is suppressed is a generic feature of multi-component ULDM. We leave the study of phenomenological indications in channels beyond the galaxy rotation curves for the future.

\subsection{Using rotation curves to constrain ULDM}
\label{sec:rot-curve}
The SPARC sample contains 175 disk galaxies~\cite{Lelli2016SPARC}.
Bar et al.~\cite{BarBlasBlumSibiryakov2018,BarBlumSun2022} used these rotation curves to
test the soliton--halo relation. In particular, Ref.~\cite{BarBlumSun2022}
constrained the soliton mass by requiring that its contribution to the
circular speed not overshoot the measured velocities.
They used the relaxation time and available mass to decide where a
soliton with the mass predicted by the soliton--halo relation should
have formed~\cite{BarBlumSun2022}. Since the
single-species time scales with $m$ and $\rho$, the formation condition then constrains the ULDM
density fraction where a soliton with that mass alone predicts too large a rotation velocity.

Here we reexamine the formation condition for two
ULDM species. As we show in the previous section, two effects can delay the formation of solitons with the masses predicted by the soliton--halo relation:
\begin{itemize}
  \item Inter-species diffusion reduces the calibrated rate for species 1
  through the last term in Eq.~\eqref{eq:initial-condensation-rate-particle1}.
  \item A low density $\rho_2$ reduces both positive terms in particle 2's
  rate [Eq.~\eqref{eq:initial-condensation-rate-particle2}].
\end{itemize}
We use $f_i=\rho_i/\rho_{\rm DM}$ to denote a density fraction,
with $f_1+f_2=1$.
We use the age of the Universe,
$t_U=13.8\,\mathrm{Gyr}$, as the available time for the soliton to form. For each positive
$\widehat{\Gamma}_i$, we use $t_{{\rm cond},i}\simeq\widehat{\Gamma}_i^{-1}$,
with $\kappa\simeq3.17$ calibrated to the P1 mean formation time in
Section~\ref{sec:simulation-evidence}. We apply this normalization
to both species in static galactic halos, including when we remove
inter-species diffusion from the species-1 rate.

We use the same spatial scales to set the Coulomb logarithm and its
applicability cut. With the common local dispersion, all self and cross
channels use
\begin{equation}
  \ln\Lambda(L)=\ln\!\left[L\min(m_1,m_2)\sigma\right],
  \qquad \ln\Lambda(L)\geq1.
  \label{eq:application-spatial-log}
\end{equation}
The small scale is the larger reduced de Broglie length, and $L$ is the
available spatial scale. We take $L=1\,\mathrm{kpc}$ in the constant-density
estimate and $L=r$ in the radial estimate. This is the leading-logarithmic
convention used for the simulation clocks in
Eq.~\eqref{eq:simulation-common-log}, so the calibration of $\kappa$ is
unchanged. The cut requires $L\geq e\max(\ell_1,\ell_2)$. We retain the same logarithm when removing inter-species diffusion.

\subsection{A constant-density estimate}
\label{sec:application-constant}

With $f_2=1-f_1$, retain equal
one-dimensional Gaussian dispersions. For each mass pair, evaluate
Eq.~\eqref{eq:application-spatial-log} at the fixed spatial scale.
The single-species rate below is a reference prefactor evaluated with
this same pair-dependent logarithm.
Using the rates in Eq.~\eqref{eq:normalized-initial-condensation-rates}, we obtain
\begin{align}
  \widehat{\Gamma}_{\rm single}(m)
  &=\frac{8\pi^2G^2\rho_{\rm DM}^2\ln\Lambda}
          {\kappa m^3\sigma^6},\notag\\
  \widehat{\Gamma}_1
  &=\widehat{\Gamma}_{\rm single}(m_1)
    \left\{1-\left[1+\left(\frac{m_1}{m_2}\right)^3\right](1-f_1)^2\right\}
    ,\notag\\
  \widehat{\Gamma}_2
  &=\widehat{\Gamma}_{\rm single}(m_2)
    \left\{1-\left[1+\left(\frac{m_2}{m_1}\right)^3\right]f_1^2\right\}.
  \label{eq:application-initial-rates}
\end{align}
In the limit of $m_2 \ll m_1$, this reduces to
\begin{align}
  \widehat{\Gamma}_1
  & \approx\widehat{\Gamma}_{\rm single}(m_1)
    \left\{1-\left(\frac{m_1}{m_2}\right)^3 (1-f_1)^2\right\}
    ,\notag\\
  \widehat{\Gamma}_2
  & \approx\widehat{\Gamma}_{\rm single}(m_2)
    \left (1-f_1^2\right )
    = \widehat{\Gamma}_{\rm single}(m_2)
    \left (f_2^2 + 2f_1 f_2 \right ).
  \label{eq:application-initial-rates-approx}
\end{align}
From this, we can also see why the most efficient way to suppress the two rates is to slow down particle 1's soliton formation by the inter-species diffusion, and particle 2 by a low density $\rho_2$, consistent with Sec.~\ref{sec:rot-curve}.


To isolate the effect of inter-species diffusion, we remove only its
negative contribution from the species-1 rate:
\begin{equation}
  \widehat{\Gamma}_1^{\rm no\,diff}
  =\widehat{\Gamma}_{\rm single}(m_1)f_1(2-f_1).
  \label{eq:application-reference}
\end{equation}
The finite masses, component densities, dispersion, and Coulomb logarithm
are held fixed. This reference is not a change of $m_2$ in
Eq.~\eqref{eq:application-spatial-log}.

To show the impact of the wave-induced inter-species diffusion,
we focus on parameter space where the following selection criteria are met.
\begin{equation}
  \begin{aligned}
    (1)\quad t_U\widehat{\Gamma}_1 &<1, \qquad
    t_U\widehat{\Gamma}_1^{\rm no\,diff}\geq1,\\
    (2)\quad t_U\widehat{\Gamma}_2 &<1.
  \end{aligned}
  \label{eq:application-age-selection}
\end{equation}
Light green shows the full region satisfying the two finite-species
conditions $t_U\widehat{\Gamma}_i<1$, for $i=1,2$. The darker subset
also satisfies the reference condition
$t_U\widehat{\Gamma}_1^{\rm no\,diff}\geq1$. It isolates the additional
region opened by inter-species diffusion. Both shades exclude points
that fail the spatial cut.

\begin{figure}[ht]
  \centering
  \includegraphics[width=0.95\textwidth]{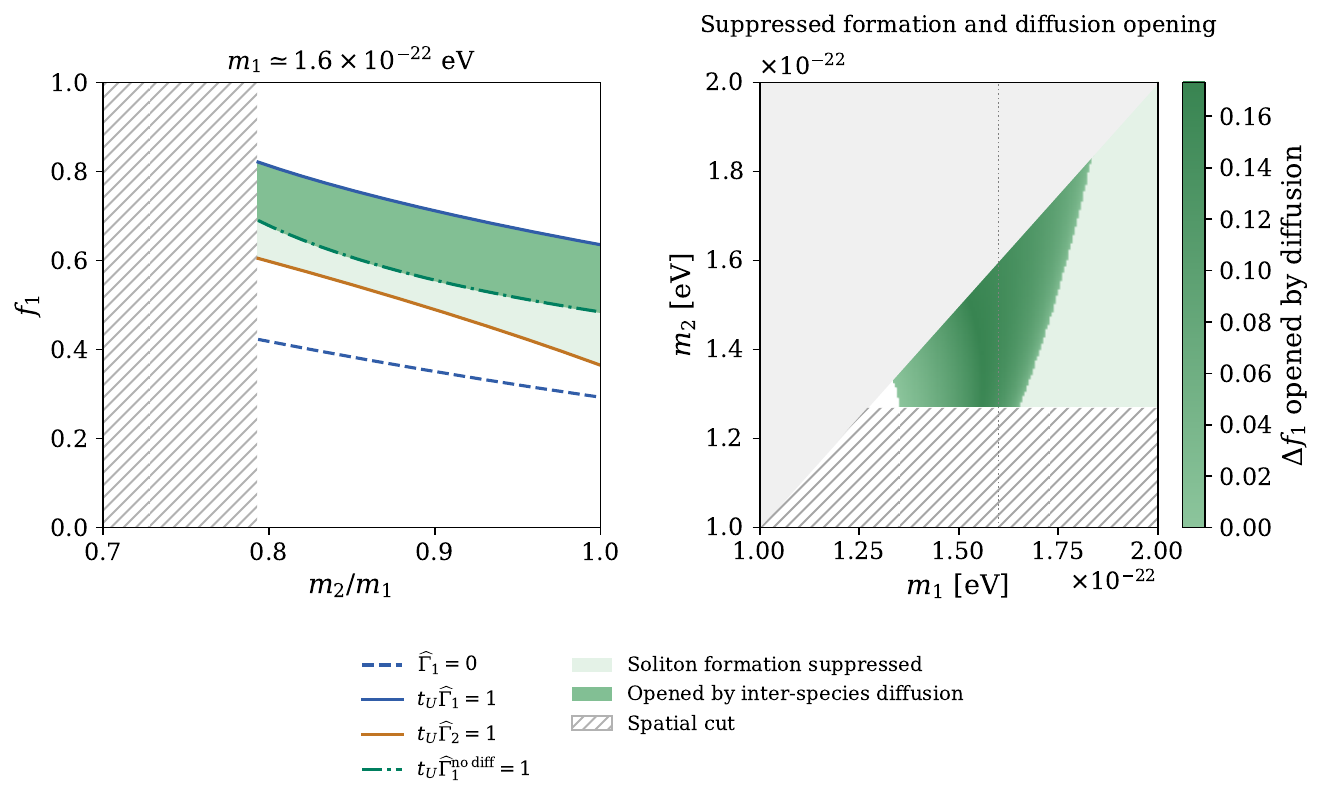}
  \caption{Constant-density formation estimate for UGC01281, with the
  NFW density and Jeans dispersion fixed at their values at
  $1\,\mathrm{kpc}$, using the spatial logarithm in
  Eq.~\eqref{eq:application-spatial-log}.
  \textbf{Left:} Age-cut boundaries and suppressed-formation intervals as
  $m_2/m_1$ varies from $0.7$ to $1$ at
  $m_1=1.6\times10^{-22}\,\mathrm{eV}$.
  Light green marks where both finite species fail the formation
  condition. Darker green marks the subset where species 1 would form
  with inter-species diffusion removed.
  \textbf{Right:} Light green marks mass pairs admitting a suppressed
  fraction interval; the darker green scale gives the additional width
  $\Delta f_1$ opened by diffusion for
  $m_1,m_2\in[1,2]\times10^{-22}\,\mathrm{eV}$.
  The vertical dotted line
  marks the $m_1$ used in the left panel. In both panels, hatching marks
  points that fail the spatial cut based on the reduced de Broglie lengths.}
  \label{fig:application-constant}
\end{figure}

For a concrete galaxy benchmark, we use the fitted NFW density and
isotropic Jeans dispersion of UGC01281 at $r=1\,\mathrm{kpc}$:
$\rho_{\rm DM}\simeq0.0218\,M_\odot\,\mathrm{pc}^{-3}$ and
$\sigma\simeq41.1\,\mathrm{km\,s}^{-1}$.
For the left-panel mass $m_1=1.6\times10^{-22}\,\mathrm{eV}$, the spatial
cut requires $m_2/m_1\gtrsim0.793$. As an admitted example, take
$m_2/m_1=0.85$ and $f_1=0.75$. The age ratios
$t_U\widehat{\Gamma}_i$ are approximately $1.11$ for particle 1 with
inter-species diffusion removed, and $0.988$ ($0.177$) for particle 1
(particle 2) with all contributions included. Here
$\ln\Lambda\simeq1.07$: diffusion moves species 1 below the age threshold,
while species 2 also remains below it.
The left panel of Figure~\ref{fig:application-constant} shows this benchmark, where $m_1$ is fixed. The right panel varies both masses to show
the range of $f_1$ over which the above selection criteria are met.

For a fixed mass pair that passes the spatial cut, the three age conditions
in Eq.~\eqref{eq:application-age-selection} admit a nonempty interval in
$f_1$ if and only if
\begin{equation}
  1<t_U\widehat{\Gamma}_{\rm single}(m_1)
    <1+\left(\frac{m_2}{m_1}\right)^3.
  \label{eq:application-local-band}
\end{equation}
Here $\widehat{\Gamma}_{\rm single}(m_1)$ uses the same pair-dependent
Coulomb logarithm as the mixture. The lower bound is necessary for the
reference without inter-species diffusion to form a soliton within $t_U$.
The upper bound allows both species to remain below the age threshold
when diffusion is included.

For the UGC01281 background above, $m_2/m_1=0.6$ requires
$m_1\geq2.12\times10^{-22}\,\mathrm{eV}$ to pass the spatial cut.
The largest allowed value of $t_U\widehat{\Gamma}_{\rm single}(m_1)$ is
$0.479$, below the lower bound in Eq.~\eqref{eq:application-local-band},
so no fraction interval satisfies the selection at this mass ratio.
For $m_2/m_1=0.8$, the spatial cut instead requires
$m_1\geq1.59\times10^{-22}\,\mathrm{eV}$ and allows
$t_U\widehat{\Gamma}_{\rm single}(m_1)$ to reach $1.13$.
This lies between the bounds $1$ and $1.512$, so a nonempty fraction
interval exists for masses near the spatial boundary.

%

\subsection{The refined estimate}
\label{sec:application-supply}

\begin{figure}[t]
  \centering
  \includegraphics[width=0.95\textwidth]{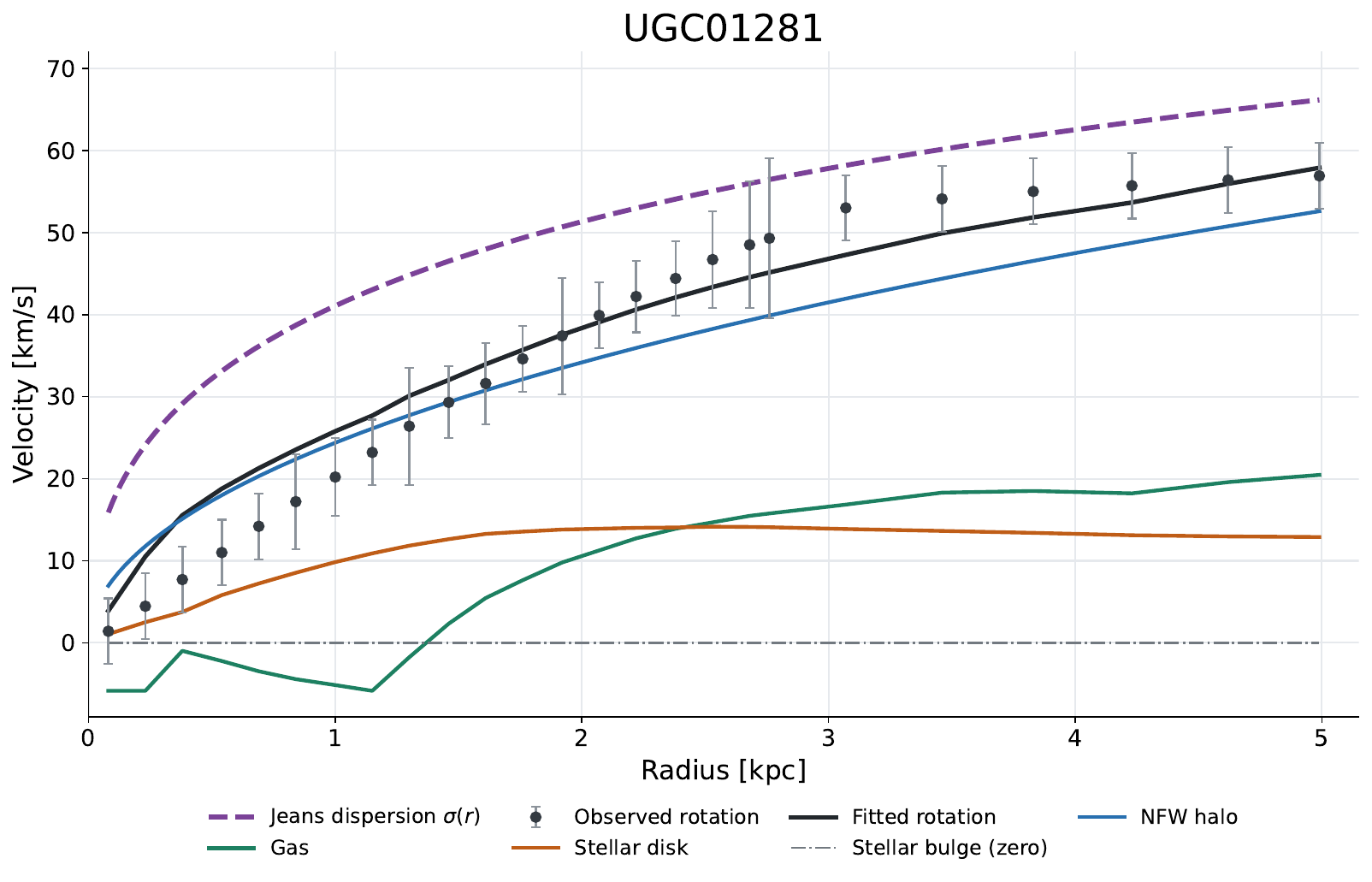}
  \caption{Velocity profiles of UGC01281 over the measured range,
  $0.08\leq r/\mathrm{kpc}\leq4.99$. Points show the observed rotation
  speeds and their uncertainties. The black curve is the fitted rotation
  curve, with contributions from the NFW halo, gas, and stellar disk and
  bulge. Stellar mass-to-light ratios are fixed to
  $0.5\,M_\odot/L_\odot$, and the bulge contribution vanishes in this
  galaxy. The gas curve shows the signed square root of its contribution
  to the squared circular speed. The dashed purple curve is the
  one-dimensional dispersion $\sigma(r)$ obtained from the isotropic
  Jeans equation using the fitted dark-matter halo.}
  \label{fig:ugc01281-velocities}
\end{figure}

We next retain the radial density and dispersion profiles of disk galaxies from the SPARC data set. Each galaxy
has a fixed NFW fit to its rotation curve, with stellar mass-to-light
ratios fixed to $0.5\,M_\odot/L_\odot$ for the disk and bulge. The local dispersion
follows the isotropic, dark-matter-only Jeans equation with an NFW halo
extended to infinity. Figure~\ref{fig:ugc01281-velocities} shows the
resulting velocity profiles for UGC01281 over its observed radial range.
Outside this range, we retain the fitted NFW profile when evaluating
the density and Jeans dispersion.

For the ULDM, we assume both species trace this density profile with
constant fractions, $f_1$ and $f_2$. We only consider radii in the range
$10^{-4}\,\mathrm{kpc}\leq r\leq\min(100\,\mathrm{kpc},r_{\rm vir})$
that satisfy $\ln[m_i\sigma(r)r]\geq1$ for both finite masses.
Here $r_{\rm vir}=r_{200}=c_{\rm NFW}r_s$, where $r_s$ is the NFW
scale radius and $c_{\rm NFW}$ is its concentration. The mean halo
density inside $r_{200}$ is 200 times the present critical density,
evaluated with $H_0=70\,\mathrm{km\,s^{-1}\,Mpc^{-1}}$.
We denote the innermost admissible radius by $r_{\rm min}$. It is
shared by the two species because both spatial cuts are imposed.

As the condensation rate is expressed in terms of local quantities, it
varies with radius. Therefore, we follow this procedure for each species $i$
to determine if a soliton of the mass predicted by single-species ULDM
simulations can form.
\begin{enumerate}
  \item Start at a radius that passes these cuts and has a local
  condensation rate of at least $1/t_U$. If no such radius exists, set
  the available mass $M_{*,i}$ to zero.
  \item Increase the radius to the outermost point that passes these cuts and satisfies
  $\widehat{\Gamma}_i(r)t_U\geq1$. Denote this radius $r_{*,i}$, where $\widehat{\Gamma}_i(r_{*,i})t_U=1$.
  \item Compute the mass of species $i$ contained within $r_{*,i}$,
  and denote it by $M_{*,i}$. This is the mass available to produce
  that species' soliton.
  \item Compare $M_{*,i}$ with the soliton mass predicted by the ULDM
  simulations, \textit{i.e.} the mass that satisfies the soliton--halo relation~\cite{Schive2014,Veltmaat2018,BarBlasBlumSibiryakov2018},
  denoted as $M_{\rm SH}(m_i)$.\footnote{Mocz et al.~\cite{Mocz2017} proposed a
  total-energy relation, which gives an upper bound on the soliton
  mass in bound, virialized systems~\cite{Blum2025}.}
  \item If $M_{*,i} < M_{\rm SH}(m_i)$, the estimated available mass is
  insufficient to assemble a soliton of mass $M_{\rm SH}(m_i)$.
\end{enumerate}

This procedure follows the relaxation-radius criterion of
Ref.~\cite{BarBlumSun2022}, with the calibrated condensation rate setting
$r_{*,i}$. We use the same cuts on radius when we remove inter-species
diffusion from the species-1 rate. For each species $i$, the available mass
 is $M_{*,i}=f_iM_{\rm NFW}(<r_{*,i})$.
We obtain the target for each galaxy $g$ from its peak observed circular
speed even if it is not the maximal velocity in the extrapolated part of the NFW profile fit, to stay conservative, as implemented in the code of Ref.~\cite{BarBlumSun2022},
\begin{equation}
  M_{{\rm SH},g}(m)
  =\frac{4.3}{Gm}\frac{V_{\max,g}}{\sqrt{2}},\qquad
  V_{\max,g}=\max_k V_{{\rm obs},g}(r_k).
  \label{eq:application-standard-target}
\end{equation}
Taking UGC01281 as an example, $V_{\max,g}=56.9\,\mathrm{km\,s^{-1}}$ is measured at $4.99\,\mathrm{kpc}$. For species $i$, the target is $M_{{\rm SH},g}(m_i)$, independently of $f_i$.

\begin{figure}[t]
  \centering
  \includegraphics[width=0.84\textwidth]{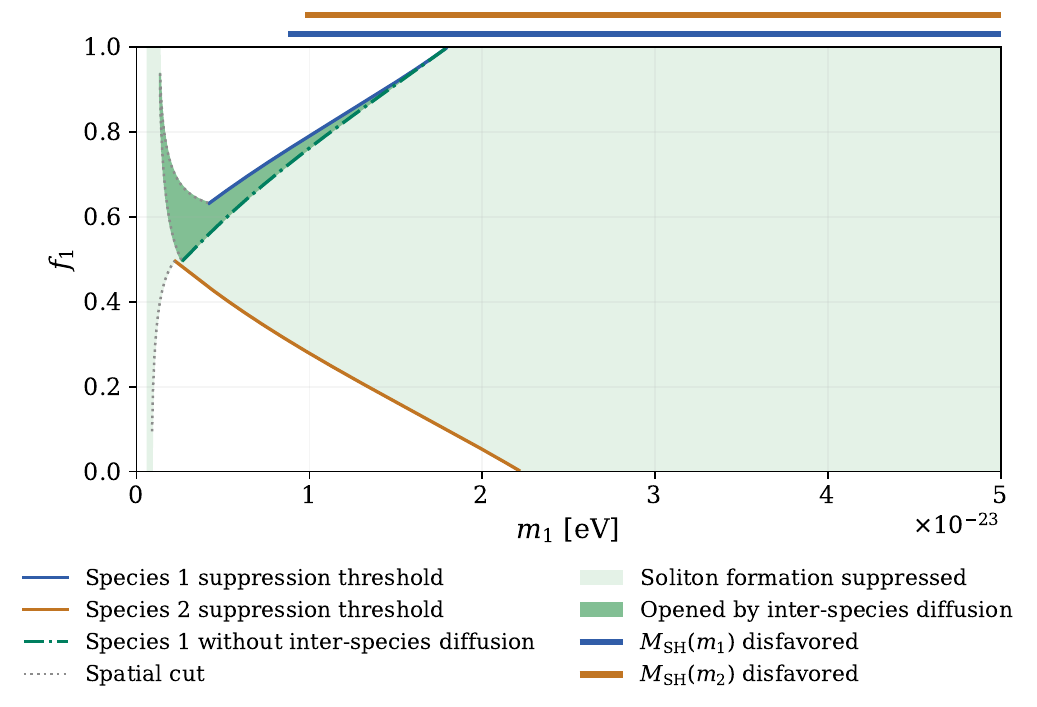}
  \caption{UGC01281 at $m_2/m_1=0.9$. The two-species calculation uses
  $t_U=13.8\,\mathrm{Gyr}$, $\kappa\simeq3.17$, and the radial logarithm
  $\ln\Lambda(r)=\ln[r\min(m_1,m_2)\sigma(r)]\geq1$.
  The blue and orange bars above the plot mark the particle masses where the
  rotation data disfavor solitons with masses $M_{\rm SH}(m_1)$ and
  $M_{\rm SH}(m_2)$, respectively. Light green marks where neither species
  reaches the mass predicted by the soliton--halo relation. Darker green
  marks where species 1 would reach that mass without inter-species
  diffusion, while both species fall short when diffusion is included.
  Dotted gray branches mark thresholds set by the spatial cut.}
  \label{fig:application-supply}
\end{figure}

Figure~\ref{fig:application-supply} shows UGC01281 at fixed $m_2/m_1=0.9$.
Light green marks the full region where neither species reaches the mass
predicted by the soliton--halo relation. Darker green marks where species 1
could reach $M_{\rm SH}(m_1)$ without inter-species diffusion, but including
diffusion prevents either species from reaching $M_{\rm SH}(m_i)$. It isolates the extra region
opened by inter-species diffusion. This additional mass interval is approximately
$1.33\times10^{-24}\lesssim m_1/\mathrm{eV}\lesssim1.80\times10^{-23}$.
Its maximum width is $\Delta f_1\simeq0.177$, including thresholds set by
the spatial cut.

The thresholds in Fig.~\ref{fig:application-supply} have two branches.
The solid blue and orange curves and the dash-dotted green curve mark
where $M_{*,i}=M_{\rm SH}(m_i)$ at
$t_U\widehat{\Gamma}_i(r_{*,i})=1$, with $r_{*,i}>r_{\rm min}$.
The dash-dotted curve uses the species-1 rate and available mass
with only inter-species diffusion removed, keeping the same masses,
Coulomb logarithm, and spatial cut.

The gray dotted branches are set by the spatial cut
$\ln[m_i\sigma(r)r]\geq1$ for both species, which defines the
innermost allowed radius $r_{\rm min}$. They mark where the fastest
allowed formation time, at that radius, equals $t_U$, while the mass
enclosed there is at least $M_{\rm SH}(m_i)$:
$t_U\widehat{\Gamma}_i(r_{*,i})=1$ at $r_{*,i}=r_{\rm min}$ and
$M_{*,i}\geq M_{\rm SH}(m_i)$.
For species 1, the colored branches mark where the available mass
$M_{*,1}$ drops below $M_{\rm SH}(m_1)$. Below the dotted branch,
the formation time exceeds $t_U$ at every allowed radius, so
$M_{*,1}=0$.

\begin{figure}[htbp]
  \centering
  \includegraphics[width=\textwidth]{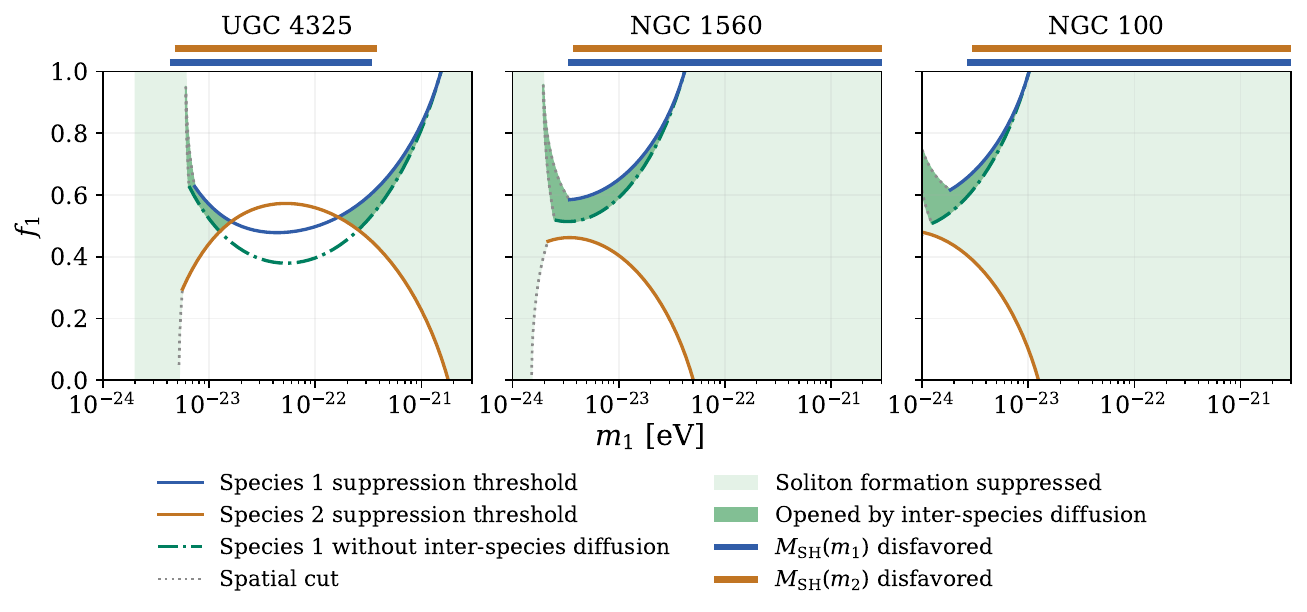}
  \caption{Thresholds for suppressed soliton formation in UGC 4325, NGC 1560, and NGC 100.
  Species 1 has particle mass $m_1$ and dark matter fraction $f_1$.
  We fix $m_2=0.9m_1$.
  As in Fig.~\ref{fig:application-supply}, the blue and orange bars mark
  where the rotation data disfavor solitons of masses $M_{\rm SH}(m_1)$
  and $M_{\rm SH}(m_2)$. Light green marks where neither species reaches
  the mass predicted by the soliton--halo relation. Darker green marks
  where species 1 would reach that mass without inter-species diffusion,
  while both species fall short when diffusion is included.
  The curves mark the thresholds for suppressed soliton formation.
  Dotted curves indicate thresholds set by the minimum
  radius allowed by the de Broglie wavelengths. We use SPARC data for UGC 4325 and
  NGC 100~\cite{Lelli2016SPARC}. For NGC 1560, we use the optical data of
  Ref.~\cite{deBlokBosma2002} and a $B$-band stellar mass-to-light ratio
  of $0.5\,M_\odot/L_\odot$.}
  \label{fig:application-other-galaxies}
\end{figure}

Figure~\ref{fig:application-other-galaxies} repeats the calculation at
the same mass ratio for the other three galaxies shown individually in
Ref.~\cite{BarBlasBlumSibiryakov2018}. All three fits give additional
intervals in darker green, with maximum fraction widths
$\Delta f_1\simeq0.129$, $0.168$, and $0.173$ for UGC 4325, NGC 1560,
and NGC 100, respectively. These maxima include thresholds set by the
spatial cut; regions bounded by mass and age equalities also remain in
all three galaxies. UGC 4325 has a separate high-mass interval from
$1.65\times10^{-22}$ to $1.53\times10^{-21}\,\mathrm{eV}$.
As a fit-range check, we extend $r_s$ from $[1,80]$ to
$[0.01,600]\,\mathrm{kpc}$ and $c_{\rm NFW}$ from $[1,10^{1.5}]$ to
$[1,200]$, retaining the original grid points. This wider NFW fit
preserves the intervals in UGC 4325 and NGC 1560,
but removes the one in NGC 100.

In UGC 4325, a species-1 soliton of mass $M_{\rm SH}(m_1)$ is disfavored throughout the
low-mass interval in darker green and in the high-mass interval up to
$m_1\simeq3.44\times10^{-22}\,\mathrm{eV}$. The selected
interval also extends beyond both bars, where neither soliton with mass $M_{\rm SH}(m_i)$
individually overshoots the data. Above
$m_1\simeq3.82\times10^{-22}\,\mathrm{eV}$, solitons of masses $M_{\rm SH}(m_1)$ and $M_{\rm SH}(m_2)$ both pass
the one-sided test individually against the SPARC curve for that galaxy.

\FloatBarrier

\section{Conclusion}

Counterintuitively, rapid gravitational stirring can delay soliton
formation in a two-species ULDM halo. Our granule and wave kinetic
descriptions distinguish random velocity diffusion, signed energy
exchange, and low-momentum growth. Random gravitational kicks
spread waves away from low momentum, while dynamical friction favors
their accumulation there. At fixed density and velocity dispersion,
lowering a component's particle mass produces larger interference
structures and stronger gravitational kicks. For the Gaussian initial
distributions studied here, this diffusion can offset friction and
self-condensation of the heavier species, separating its scattering
and formation times.
In addition to the usual Boltzmann computation, we also show that, in the multi-component scenario, the quasi-particle energy transfer estimate gives a fairly good approximation to the condensation rate.

Formation and survival also respond differently to these fluctuations.
Our tidal-heating estimate shows that interference structures larger
than an existing core mainly accelerate it as a whole. Only differences
in the force across the core excite internal motion, so these large
structures heat it less efficiently. As a result, the soliton--halo relation is not expected to have a significant change due to the presence of a second ULDM component.

We identify where the soliton formation can get significantly delayed, and highlight the new parameter space where the delay is dominated by the inter-species diffusion. We also show that in the multi-component ULDM scenario, neither ULDM component can form a soliton faster than the single-species case, contrary to the naive estimate using the relaxation time scale.

On the phenomenological aspect, we show that the presence of a second ULDM species can significantly change the constraint contours compared with the case in which the extra species is a heavy CDM species. This is due to (1) inter-species diffusion and the resulting delay in soliton formation; (2) the extra ULDM can potentially form a soliton core as well.

\acknowledgments

We thank Xiao-Jun Bi, Lingfeng Li, Mehrdad Mirbabayi, Joshua T. Ruderman, Yue-Lin Sming Tsai, Giovanni Villadoro, Da-Neng Yang, and Run-Min Yao for helpful discussions.
CS is partly supported by the National Natural Science Foundation of China
(NSFC) under Grant No.~12547104.

\paragraph{AI use declaration.}
The authors used GPT-6.1 Sol and GPT-6.2 Sol (OpenAI) for language
editing and assistance with the simulations in
Section~\ref{sec:simulation-evidence} and
Appendix~\ref{app:simulation-details}.
The authors reviewed the AI-assisted work, checked the numerical
implementation against short evolutions with the publicly available
code \textsc{Jaxion}~\cite{Mocz2026Jaxion}, and applied the six
soliton-formation criteria in Section~\ref{sec:simulation-evidence} when determining soliton formation times.
The authors take full responsibility for the manuscript.

\appendix
\section{Gravitational scattering}
\label{app:gravitational-scattering}

Consider an isolated Newtonian encounter between two granules treated
as point masses $M_i$ and $M_j$. These are the effective granule masses,
rather than the microscopic particle masses $m_i$ and $m_j$.
The incoming relative speed $u$ and impact parameter $b$ are defined
at infinity, where the mutual potential energy vanishes. We neglect
external forces during the encounter.

\paragraph{Relative motion.}
Let $\boldsymbol r=\boldsymbol r_i-\boldsymbol r_j$ be the relative
separation and $r=|\boldsymbol r|$. Newton's law gives
\begin{equation}
  \ddot{\boldsymbol r}_i=-GM_j\frac{\boldsymbol r}{r^3},
  \qquad
  \ddot{\boldsymbol r}_j=+GM_i\frac{\boldsymbol r}{r^3}.
  \label{eq:scattering-individual-accelerations}
\end{equation}
The accelerated granule's mass cancels between gravitational force
and inertia. Subtracting the two accelerations yields
\begin{equation}
  \ddot{\boldsymbol r}
  =\ddot{\boldsymbol r}_i-\ddot{\boldsymbol r}_j
  =-G(M_i+M_j)\frac{\boldsymbol r}{r^3}.
  \label{eq:scattering-relative-acceleration}
\end{equation}
The sum of the masses appears because both granules accelerate toward
each other. The relative orbit lies in a plane. Conservation of angular
momentum and energy per unit reduced mass gives
\begin{equation}
  r^2\dot\phi=bu,
  \qquad
  \frac12|\dot{\boldsymbol r}|^2-\frac{G(M_i+M_j)}{r}
  =\frac{u^2}{2}.
  \label{eq:scattering-invariants}
\end{equation}

\paragraph{Scattering angle.}
Choose the polar angle $\phi=0$ at closest approach. Using
$r^2\dot\phi=bu$ to change the independent variable from time to angle,
Eq.~\eqref{eq:scattering-relative-acceleration} becomes
\begin{equation}
  \frac{\mathrm d^2(1/r)}{\mathrm d\phi^2}+\frac1r
  =\frac{G(M_i+M_j)}{b^2u^2}.
  \label{eq:scattering-orbit-equation}
\end{equation}
Its solution is a hyperbola,
\begin{equation}
  \frac1r=\frac{G(M_i+M_j)}{b^2u^2}(1+e\cos\phi),
  \qquad
  e^2-1=\frac{b^2u^4}{G^2(M_i+M_j)^2},
  \label{eq:scattering-orbit}
\end{equation}
where the eccentricity $e>1$ is fixed by the energy in
Eq.~\eqref{eq:scattering-invariants}. At the incoming and outgoing
infinities, $\phi=\mp\phi_\infty$ and
$\cos\phi_\infty=-1/e$. The incoming relative velocity points opposite
the incoming radial direction, while the outgoing relative velocity
points along the outgoing radial direction. The angle between the
two velocities is therefore $\theta=2\phi_\infty-\pi$, giving
\begin{equation}
  \sin\frac{\theta}{2}=\frac1e,
  \qquad
  \tan\frac{\theta}{2}
  =\frac1{\sqrt{e^2-1}}
  =\frac{G(M_i+M_j)}{bu^2}.
  \label{eq:scattering-angle}
\end{equation}
In particular, $b=G(M_i+M_j)/u^2$ corresponds to a relative deflection
of $90^\circ$.

\paragraph{Velocity kick and reference frame.}
Write the instantaneous relative velocity as
$\boldsymbol u=\boldsymbol v_i-\boldsymbol v_j$. The center-of-mass
velocity is constant, so
\begin{equation}
  \boldsymbol v_i=\boldsymbol V_{\rm cm}
  +\frac{M_j}{M_i+M_j}\boldsymbol u,
  \qquad
  \boldsymbol V_{\rm cm}
  =\frac{M_i\boldsymbol v_i+M_j\boldsymbol v_j}{M_i+M_j},
  \label{eq:scattering-cm-velocity}
\end{equation}
and hence
$\Delta\boldsymbol v_i=M_j\Delta\boldsymbol u/(M_i+M_j)$.
Energy conservation implies
$|\boldsymbol u_{\rm in}|=|\boldsymbol u_{\rm out}|=u$.
Their vector difference satisfies
\begin{equation}
  |\Delta\boldsymbol u|^2
  =2u^2(1-\cos\theta)
  =4u^2\sin^2\frac{\theta}{2}.
  \label{eq:scattering-relative-kick}
\end{equation}
Combining these relations with Eq.~\eqref{eq:scattering-angle} gives
the exact point-mass velocity kick,
\begin{equation}
  |\Delta\boldsymbol v_i|
  =\frac{2M_j}{M_i+M_j}u\sin\frac{\theta}{2}
  =\frac{2GM_j}{bu}
  \left[1+\left(\frac{G(M_i+M_j)}{bu^2}\right)^2\right]^{-1/2}.
  \label{eq:scattering-exact-kick}
\end{equation}
For weak deflection, $G(M_i+M_j)/(bu^2)\ll1$, this reduces to
\begin{equation}
  |\Delta\boldsymbol v_i|\simeq\frac{2GM_j}{bu}.
  \label{eq:scattering-weak-kick}
\end{equation}
The total mass controlling the relative deflection cancels the
factor converting relative motion into the motion of granule $i$.
Thus $M_i$ drops out at leading order without a small-mass-ratio
assumption; it remains in the exact result and in the weak-deflection
condition.

The derivation can be performed in the center-of-mass frame.
The velocity change is invariant under a constant Galilean boost. The kick therefore also applies in the halo frame or the
inertial frame where granule $j$ is initially at rest; in the latter
frame, $j$ subsequently recoils. Kinetic-energy changes, by contrast,
are frame dependent, as in Eq.~\eqref{eq:drift-versus-diffusion}.
Each granule's asymptotic kinetic energy is unchanged in the
center-of-mass frame, even though its velocity direction changes.

\paragraph{Population-averaged energy transfer.}
Equation~\eqref{eq:scattering-cm-velocity} and conservation of the
relative speed give the exact single-encounter energy change in any
fixed inertial frame,
\begin{equation}
  \Delta K_i=\frac{M_iM_j}{M_i+M_j}
  \boldsymbol V_{\rm cm}\cdot\Delta\boldsymbol u.
  \label{eq:scattering-single-encounter-energy}
\end{equation}
At fixed incoming velocities and impact-parameter magnitude, averaging
over the azimuth of the impact parameter cancels the transverse kick
and gives $\langle\Delta\boldsymbol u\rangle_{\rm az}
=(\cos\theta-1)\boldsymbol u$.
Using the weak-deflection angle from Eq.~\eqref{eq:scattering-angle}
and integrating over the encounter rate
$2\pi b\,\mathrm db\,(\rho_j/M_j)u$ therefore yields
\begin{equation}
  \left.\dot K_{i\leftarrow j}\right|_{\boldsymbol v_i,\boldsymbol v_j}
  =-4\pi G^2\rho_jM_i(M_i+M_j)\ln\Lambda_{ij}
  \frac{\boldsymbol V_{\rm cm}\cdot\boldsymbol u}{u^3}.
  \label{eq:scattering-energy-rate-fixed-velocities}
\end{equation}
Here $\boldsymbol u$ is the incoming relative velocity, and
$\ln\Lambda_{ij}=\int\mathrm db/b$ is held constant in the remaining
velocity average.

For independent Maxwellians with zero mean and one-dimensional
dispersion $\sigma/\sqrt2$, each component of the relative velocity
has variance $\sigma^2$. The conditional center-of-mass velocity and
the mean inverse relative speed are
\begin{equation}
  \langle\boldsymbol V_{\rm cm}\mid\boldsymbol u\rangle
  =\frac{M_i-M_j}{2(M_i+M_j)}\boldsymbol u,
  \qquad
  \left\langle\frac1u\right\rangle
  =\sqrt{\frac2\pi}\frac1\sigma.
  \label{eq:scattering-granule-velocity-averages}
\end{equation}
Substitution into Eq.~\eqref{eq:scattering-energy-rate-fixed-velocities}
gives Eq.~\eqref{eq:granule-energy-transfer}. Thus the net transfer
includes both dynamical friction and diffusion, and vanishes for equal
granule masses at the assumed common dispersion.

\paragraph{Soliton survival scale.}
For a soliton made of species 1 with $\Gamma_1>0$, equating
$\Gamma_1/\kappa$ in Eq.~\eqref{eq:initial-condensation-rate} to
$|\Gamma_{{\rm evap},1}|$ in Eq.~\eqref{eq:evaporation-finite-size} gives
\begin{equation}
  \frac{\epsilon_{s,1}}{\sigma^2}
  \simeq \frac{\kappa}{12\ln\Lambda}
  \frac{\displaystyle\sum_{j=1}^2
  \frac{\rho_j^2}{m_j^3}\min\!\left(1,\frac{R_{s,1}^2}{\ell_j^2}\right)}
  {\displaystyle\frac{\rho_1^2+2\rho_1\rho_2}{m_1^3}
   -\frac{\rho_2^2}{m_2^3}}.
  \label{eq:soliton-survival-threshold}
\end{equation}
Since $R_{s,1}\sim1/(m_1\sigma_{s,1})$ and $\epsilon_{s,1}\sim\sigma_{s,1}^2$,
this condition fixes $\sigma_{s,1}/\sigma$ at fixed density ratio,
particle-mass ratio, and Coulomb logarithm.

For $m_2\ll m_1$, positive $\Gamma_1$ requires
$\rho_2/\rho_1\lesssim(m_2/m_1)^{3/2}$. In the regime
$\ell_1\lesssim R_{s,1}\ll\ell_2$, the separate contributions to
Eq.~\eqref{eq:evaporation-finite-size} therefore satisfy
\begin{equation}
  \frac{|\Gamma_{{\rm evap},1\leftarrow2}|}{|\Gamma_{{\rm evap},1\leftarrow1}|}
  \sim\left(\frac{\rho_2}{\rho_1}\right)^2
  \frac{m_1}{m_2}\left(\frac{\sigma}{\sigma_{s,1}}\right)^2
  \lesssim\left(\frac{m_2}{m_1}\right)^2
  \left(\frac{\sigma}{\sigma_{s,1}}\right)^2.
  \label{eq:light-species-heating-bound}
\end{equation}
Thus the large granules of a light species give only a small heating
correction near $\sigma_{s,1}\sim\sigma$ in the positive-growth regime.
Neglecting that contribution leaves $\rho_1^2/m_1^3$ in the numerator
of Eq.~\eqref{eq:soliton-survival-threshold}. Using
Eq.~\eqref{eq:initial-condensation-rate} then gives
Eq.~\eqref{eq:heavy-species-survival-scale}.
A large change in the balance can arise from the small condensation
rate in the denominator. The reduction assumes $R_{s,1}\gtrsim\ell_1$;
for a more compact core, both finite-size factors must be retained.

\section{Inter-species friction and diffusion -- the collision term}
\label{app:condensation-kinetics}

The granule description fixes the random gravitational kicks from the
ambient waves. A closed kinetic description must also include the
waves' response to those fluctuations. We start with the full Bose
collision term, expand it for small momentum transfers, and evaluate
the resulting transfer tensor. This gives diffusion and reciprocal
response within one conserving operator. We then apply that operator
to the initial Gaussian occupations to obtain their low-momentum
growth rates. The corresponding single-species derivations from
the collision integral and from classical fields are given in
Ref.~\cite{BarOr2021}, Sections III and IV.

 For one internal
state per species, our dimensionless occupation convention is
\begin{equation}
  n_i=\int\frac{\mathrm d^3p}{(2\pi)^3}f_i(\boldsymbol p),
  \qquad
  f_i(\boldsymbol v)\equiv f_i(m_i\boldsymbol v).
  \label{eq:kinetic-occupation}
\end{equation}
The calculation assumes weak interactions, random phases, a locally
homogeneous bath, and evolution slow compared with wave correlation
times. We take the high-occupation limit after writing the full
collision term. Collective amplification and the dynamics of a formed
soliton are outside this local estimate.

\paragraph{Full collision term.}
Consider the elastic process
\begin{equation}
 i(\boldsymbol p)+j(\boldsymbol p')
 \;\longleftrightarrow\;
 i(\boldsymbol k)+j(\boldsymbol k').
 \label{eq:wave-scattering-process}
\end{equation}
The forward process removes occupation from the species-$i$ mode
at $\boldsymbol p$; the reverse process adds occupation to it.
Integrating over the partner's incoming momentum and both outgoing
momenta gives
\begin{align}
 C_{ij}(\boldsymbol p)
 \equiv\left.\frac{\partial f_i(\boldsymbol p)}{\partial t}\right|_j
 ={}&\frac{1}{1+\delta_{ij}}
 \int\frac{\mathrm d^3p'}{(2\pi)^3}
      \frac{\mathrm d^3k}{(2\pi)^3}
      \frac{\mathrm d^3k'}{(2\pi)^3}
 (2\pi)^4
 \notag\\
 &\times\delta^{(3)}(\boldsymbol p+\boldsymbol p'
                    -\boldsymbol k-\boldsymbol k')
 \delta\!\left[\epsilon_i(\boldsymbol p)+\epsilon_j(\boldsymbol p')
              -\epsilon_i(\boldsymbol k)-\epsilon_j(\boldsymbol k')\right]
 \notag\\
 &\times|\mathcal M_{ij}(\boldsymbol p,\boldsymbol p';
                       \boldsymbol k,\boldsymbol k')|^2
 \Bigl\{f_i(\boldsymbol k)f_j(\boldsymbol k')
       [1+f_i(\boldsymbol p)][1+f_j(\boldsymbol p')]
 \notag\\
 &\hspace{4em}
 -f_i(\boldsymbol p)f_j(\boldsymbol p')
       [1+f_i(\boldsymbol k)][1+f_j(\boldsymbol k')]\Bigr\}.
 \label{eq:full-bose-collision}
\end{align}
Here $\epsilon_i(\boldsymbol p)=p^2/(2m_i)$, and
$\mathcal M_{ij}$ is the nonrelativistic scattering matrix element
with one-particle normalization
$\langle\boldsymbol p|\boldsymbol k\rangle
=(2\pi)^3\delta^{(3)}(\boldsymbol p-\boldsymbol k)$.
The Dirac delta functions impose momentum and kinetic-energy
conservation. The Kronecker delta $\delta_{ij}$ gives a final-state
factor $1/2$ for identical particles, so each outgoing pair is counted
once. No incoming-state factor is needed because $\boldsymbol p$ is fixed.
The first product is gain and the second is loss. Each factor $1+f$
describes Bose stimulation into a final mode of that species. The
total collision term is $\partial_t f_i=\sum_j C_{ij}$.

The Newtonian interaction has Fourier transform
$\widehat V_{ij}(\boldsymbol q)=-4\pi Gm_im_j/q^2$.
In the Born approximation,
\begin{equation}
 \mathcal M_{ij}(\boldsymbol p,\boldsymbol p';
                \boldsymbol k,\boldsymbol k')
 =\begin{cases}
 \widehat V_{ij}(\boldsymbol k-\boldsymbol p),&i\ne j,\\[0.5ex]
 \widehat V_{ii}(\boldsymbol k-\boldsymbol p)
 +\widehat V_{ii}(\boldsymbol k'-\boldsymbol p),&i=j.
 \end{cases}
 \label{eq:born-scattering-matrix-element}
\end{equation}
For identical bosons, the direct and exchange amplitudes add before
squaring.

Integrating over $\boldsymbol k'$ with the momentum delta function
and setting $\boldsymbol k=\boldsymbol p+\boldsymbol q$, so that
$\boldsymbol k'=\boldsymbol p'-\boldsymbol q$, gives
\begin{align}
 C_{ij}(\boldsymbol p)
 ={}&\int\frac{\mathrm d^3p'}{(2\pi)^3}
       \int\frac{\mathrm d^3q}{(2\pi)^3}
       \mathcal W_{ij}(\boldsymbol p,\boldsymbol p';\boldsymbol q)
 \notag\\
 &\times\Bigl\{
 f_i(\boldsymbol p+\boldsymbol q)f_j(\boldsymbol p'-\boldsymbol q)
 [1+f_i(\boldsymbol p)][1+f_j(\boldsymbol p')]
 \notag\\
 &\hspace{2em}
 -f_i(\boldsymbol p)f_j(\boldsymbol p')
 [1+f_i(\boldsymbol p+\boldsymbol q)]
 [1+f_j(\boldsymbol p'-\boldsymbol q)]\Bigr\}.
 \label{eq:momentum-transfer-bose-collision}
\end{align}
The transition-rate weight is
\begin{equation}
 \mathcal W_{ij}(\boldsymbol p,\boldsymbol p';\boldsymbol q)
 =2\pi\delta(\Delta E)
 \begin{cases}
 |\widehat V_{ij}(\boldsymbol q)|^2,&i\ne j,\\[0.5ex]
 \dfrac12\left|\widehat V_{ii}(\boldsymbol q)
 +\widehat V_{ii}(\boldsymbol p'-\boldsymbol p-\boldsymbol q)
 \right|^2,&i=j.
 \end{cases}
 \label{eq:bose-transition-rate}
\end{equation}
Here $\Delta E$ is final minus initial kinetic energy, evaluated below.
The factor $2\pi$ and the energy delta function follow from Fermi's
golden rule in our phase-space convention. We first reduce the distinct-species
channel; the identical-particle counting will be included when extending
the result to self scattering.

\paragraph{High occupation and small momentum transfers.}
In gain minus loss, the quartic occupation products cancel exactly.
The remaining quadratic terms are subleading at large occupation.
Keeping the cubic terms leaves
\begin{align}
 \text{gain}-\text{loss}\simeq{}&
 f_i(\boldsymbol p+\boldsymbol q)f_j(\boldsymbol p'-\boldsymbol q)
 [f_i(\boldsymbol p)+f_j(\boldsymbol p')]
 \notag\\
 &-f_i(\boldsymbol p)f_j(\boldsymbol p')
 [f_i(\boldsymbol p+\boldsymbol q)
  +f_j(\boldsymbol p'-\boldsymbol q)].
 \label{eq:wave-gain-loss}
\end{align}
The cancellation must precede the high-occupation approximation.
This cubic expression also follows from the random-phase classical
wave collision integral.

Weak deflections transfer momenta small compared with the scale on
which the occupations vary. We therefore expand, for example,
\begin{equation}
 f_i(\boldsymbol p+\boldsymbol q)
 =f_i+q_\alpha\partial_{p_\alpha}f_i
 +\frac12q_\alpha q_\beta
       \partial_{p_\alpha}\partial_{p_\beta}f_i+\cdots.
 \label{eq:occupation-transfer-expansion}
\end{equation}
In this expansion, $f_i$ without an argument is evaluated at
$\boldsymbol p$, and $f_j$ at $\boldsymbol p'$. Greek indices label
Cartesian components and repeated indices are summed.

\begin{samepage}
Substitution into Eq.~\eqref{eq:wave-gain-loss} gives
\begin{align}
 \text{gain}-\text{loss}
 ={}&q_\beta\mathcal J_{ij,\beta}
 +\frac12q_\alpha q_\beta
  (\partial_{p_\alpha}-\partial_{p'_\alpha})
       \mathcal J_{ij,\beta}+\cdots,
 \label{eq:gain-loss-transfer-expansion}\\
 \mathcal J_{ij,\beta}
 \equiv{}&f_j^2\partial_{p_\beta}f_i
          -f_i^2\partial_{p'_\beta}f_j.
 \label{eq:reciprocal-flux-bracket}
\end{align}
\end{samepage}

\paragraph{Energy conservation and recoil in the transition rate.}
The transition rate must be expanded along with the occupations,
because its energy constraint also depends on the transfer.
For the process in Eq.~\eqref{eq:wave-scattering-process}, final
minus initial kinetic energy is
\begin{align}
 \Delta E
 &\equiv\frac{|\boldsymbol p+\boldsymbol q|^2-p^2}{2m_i}
       +\frac{|\boldsymbol p'-\boldsymbol q|^2-p'^2}{2m_j}
 \notag\\
 &=\boldsymbol q\cdot\boldsymbol u
       +\frac{q^2}{2}\left(\frac1{m_i}+\frac1{m_j}\right),
 \qquad
 \boldsymbol u=\frac{\boldsymbol p}{m_i}
                  -\frac{\boldsymbol p'}{m_j}.
 \label{eq:scattering-energy-difference}
\end{align}
The delta function selects transfers with $\Delta E=0$.
The first term uses the incoming relative velocity $\boldsymbol u$;
the second is the recoil correction. The distinct-species rate is
therefore
\begin{equation}
 \mathcal W_{ij}(\boldsymbol p,\boldsymbol p';\boldsymbol q)
 =2\pi|\widehat V_{ij}(\boldsymbol q)|^2
 \delta\!\left[
 \boldsymbol q\cdot\boldsymbol u
 +\frac{q^2}{2}\left(\frac1{m_i}+\frac1{m_j}\right)\right].
 \label{eq:rate-with-recoil}
\end{equation}
At fixed incoming momenta this full rate is not even under
$\boldsymbol q\to-\boldsymbol q$: the linear energy term changes
sign, while the recoil term does not.

We retain recoil by expanding the energy delta function directly:
\begin{align}
 \delta(\Delta E)
 ={}&\delta(\boldsymbol q\cdot\boldsymbol u)
 \notag\\
 &+\frac{q^2}{2}\left(\frac1{m_i}+\frac1{m_j}\right)
 \delta'(\boldsymbol q\cdot\boldsymbol u)+\cdots.
 \label{eq:transition-transfer-expansion}
\end{align}
This is a distributional Taylor expansion inside the collision
integral; $\delta'$ denotes differentiation with respect to its
scalar argument. At fixed transfer direction, $\delta$ scales as
$q^{-1}$ and $\delta'$ as $q^{-2}$. Consequently, recoil times the
linear occupation shift contributes at the same retained order as
the leading delta function times the quadratic occupation shift.

It is useful to follow both contributions of the leading delta
function explicitly. With symmetric cutoffs on the transfer
magnitude, its product with the linear occupation term gives
\begin{equation}
 \int\mathrm d^3q\,|\widehat V_{ij}(\boldsymbol q)|^2
 \delta(\boldsymbol q\cdot\boldsymbol u)\,
 q_\beta\mathcal J_{ij,\beta}=0.
 \label{eq:odd-transfer-cancellation}
\end{equation}
Here $\mathcal J_{ij,\beta}$ is independent of $\boldsymbol q$,
and $|\widehat V_{ij}|^2$ depends only on $q^2$.
The potential weight and leading delta function are even under
$\boldsymbol q\to-\boldsymbol q$, while $q_\beta$ is odd.
Their contributions cancel between opposite transfer directions.
In contrast, the product of the leading delta function with the
quadratic occupation term is even and must be retained.

The recoil contribution can be written in the same derivative
notation by the chain rule:
\begin{equation}
 q_\alpha(\partial_{p_\alpha}-\partial_{p'_\alpha})
 \delta(\boldsymbol q\cdot\boldsymbol u)
 =q^2\left(\frac1{m_i}+\frac1{m_j}\right)
 \delta'(\boldsymbol q\cdot\boldsymbol u).
 \label{eq:recoil-delta-chain-rule}
\end{equation}
\begin{samepage}
Suppressing the common factor
$2\pi|\widehat V_{ij}(\boldsymbol q)|^2$ and the integration
measures, the two surviving contributions combine by the product rule:
\begin{align}
 &\underbrace{\frac12q_\alpha q_\beta
 \delta(\boldsymbol q\cdot\boldsymbol u)
 (\partial_{p_\alpha}-\partial_{p'_\alpha})\mathcal J_{ij,\beta}
 }_{\text{leading delta function times quadratic occupation shift}}
 \notag\\[0.8ex]
 &+\underbrace{\frac12q_\alpha q_\beta
 \left[(\partial_{p_\alpha}-\partial_{p'_\alpha})
 \delta(\boldsymbol q\cdot\boldsymbol u)\right]\mathcal J_{ij,\beta}
 }_{\text{recoil correction times linear occupation shift}}
 \notag\\[0.8ex]
 &=\frac12q_\alpha q_\beta
 (\partial_{p_\alpha}-\partial_{p'_\alpha})
 \left[\delta(\boldsymbol q\cdot\boldsymbol u)
       \mathcal J_{ij,\beta}\right].
 \label{eq:transfer-product-rule}
\end{align}
\end{samepage}
The leading delta function supplies the derivative of the occupation
bracket, and recoil supplies the derivative of the delta function.
Restoring the common factor and measures gives
\begin{align}
 C_{ij}(\boldsymbol p)\simeq{}&
 \frac12\int\frac{\mathrm d^3p'}{(2\pi)^3}
 \int\frac{\mathrm d^3q}{(2\pi)^3}
 q_\alpha q_\beta
 \notag\\
 &\hspace{3em}\times
 (\partial_{p_\alpha}-\partial_{p'_\alpha})
 \left[2\pi|\widehat V_{ij}(\boldsymbol q)|^2
 \delta(\boldsymbol q\cdot\boldsymbol u)\mathcal J_{ij,\beta}\right].
 \label{eq:collision-transfer-expansion}
\end{align}
The potential weight is independent of $\boldsymbol p,\boldsymbol p'$,
so it passes through the momentum derivatives.
The $\boldsymbol p'$ derivative has a vanishing boundary integral for
decaying occupations. Moving the remaining derivative outside gives
\begin{align}
 C_{ij}(\boldsymbol p)
 &\simeq\frac{\partial}{\partial p_\alpha}
 \int\frac{\mathrm d^3p'}{(2\pi)^3}
 K_{\alpha\beta}(\boldsymbol u)
 \mathcal J_{ij,\beta},
 \label{eq:landau-before-kernel-evaluation}\\
 K_{\alpha\beta}(\boldsymbol u)
 &\equiv\frac12\int\frac{\mathrm d^3q}{(2\pi)^3}
 2\pi|\widehat V_{ij}(\boldsymbol q)|^2
 \delta(\boldsymbol q\cdot\boldsymbol u)q_\alpha q_\beta.
 \label{eq:kinetic-transfer-moment}
\end{align}
Equation~\eqref{eq:landau-before-kernel-evaluation} is the Landau
approximation to the collision integral. Again, this approximation
assumes that relaxation is dominated by weak deflections and that the
occupations vary smoothly over the relevant momentum transfers, so
higher transfer moments can be neglected. It inherits
the weak-interaction, random-phase, locally homogeneous kinetic
assumptions stated above, with evolution slow compared with wave
correlation times. The cubic occupation bracket additionally requires
large occupation numbers in the modes that dominate the collision
integral. Collective amplification is neglected, and
the occupations and their derivatives must decay sufficiently rapidly
for the momentum-space boundary fluxes to vanish.

Its kernel $K_{\alpha\beta}$
is the second momentum-transfer moment, with the factor $1/2$
inherited from the expansion. The first moment measures the mean
kick; the second measures the spreading caused by kicks, even when
their mean is zero. Thus this tensor is required by the diffusion
term, with the bath occupations still supplied by
$\mathcal J_{ij,\beta}$.

\paragraph{Evaluation of the transfer tensor.}
Inserting the Newtonian potential into
Eq.~\eqref{eq:kinetic-transfer-moment} separates the magnitude and
direction of the transfer:
\begin{align}
 K_{\alpha\beta}(\boldsymbol u)
 &=2G^2m_i^2m_j^2\int\mathrm d^3q\,
    \frac{q_\alpha q_\beta}{q^4}
    \delta(\boldsymbol q\cdot\boldsymbol u)
 \notag\\
 &=2G^2m_i^2m_j^2
   \int_{q_{\min}}^{q_{\max}}\frac{\mathrm dq}{q}
   \int\mathrm d\Omega_{\boldsymbol q}\,
   \hat q_\alpha\hat q_\beta
   \delta(\hat{\boldsymbol q}\cdot\boldsymbol u).
 \label{eq:transfer-radial-angular-integral}
\end{align}
The numerical prefactor follows from
$\tfrac12(2\pi)(4\pi)^2/(2\pi)^3=2$.
In the last line, $\mathrm d^3q=q^2\mathrm dq\,\mathrm d\Omega$,
$q_\alpha q_\beta=q^2\hat q_\alpha\hat q_\beta$, and
$\delta(q\hat{\boldsymbol q}\cdot\boldsymbol u)
=q^{-1}\delta(\hat{\boldsymbol q}\cdot\boldsymbol u)$ for $q>0$.

\begin{samepage}
To evaluate the angular integral, choose coordinates with
$\boldsymbol u=u\hat{\boldsymbol z}$.
The transfer direction is then
$\hat{\boldsymbol q}
=(\sin\theta\cos\phi,\sin\theta\sin\phi,\cos\theta)$.
Since $\mathrm d\Omega=\mathrm d\phi\,\mathrm d(\cos\theta)$ and
$\delta(u\cos\theta)=u^{-1}\delta(\cos\theta)$, the delta function
restricts the transfer to the transverse plane. On that plane,
$\hat{\boldsymbol q}=(\cos\phi,\sin\phi,0)$. Therefore
\begin{align}
 &\int\mathrm d\Omega_{\boldsymbol q}\,
 \hat q_\alpha\hat q_\beta
 \delta(\hat{\boldsymbol q}\cdot\boldsymbol u)
 \notag\\
 &\quad=\frac1u\int_0^{2\pi}\mathrm d\phi\,
 \begin{pmatrix}
 \cos^2\phi&\cos\phi\sin\phi&0\\
 \cos\phi\sin\phi&\sin^2\phi&0\\
 0&0&0
 \end{pmatrix}_{\!\alpha\beta}
 =\frac\pi u
 \begin{pmatrix}1&0&0\\0&1&0\\0&0&0\end{pmatrix}_{\!\alpha\beta}.
 \label{eq:transfer-angular-integral}
\end{align}
\end{samepage}
In arbitrary coordinates, this matrix projects onto the plane
perpendicular to $\boldsymbol u$. This identifies the transverse tensor:
\begin{equation}
 T_{\alpha\beta}(\boldsymbol u)
 =\frac{\delta_{\alpha\beta}-u_\alpha u_\beta/u^2}{u},
 \qquad
 \int\mathrm d\Omega_{\boldsymbol q}\,
 \hat q_\alpha\hat q_\beta
 \delta(\hat{\boldsymbol q}\cdot\boldsymbol u)
 =\pi T_{\alpha\beta}(\boldsymbol u).
 \label{eq:kinetic-tensor}
\end{equation}
This is an unnormalized angular integral: the total angular weight is
$2\pi/u$, and a normalized directional average would give one half
of the transverse projector. The collision kernel requires the full
angular weight.

The remaining radial integral is logarithmic. With cutoffs delimiting
the range of the weak-transfer description,
\begin{equation}
 \ln\Lambda_{ij}\equiv
 \int_{q_{\min}}^{q_{\max}}\frac{\mathrm dq}{q}
 =\ln\frac{q_{\max}}{q_{\min}},
 \qquad
 K_{\alpha\beta}(\boldsymbol u)
 =2\pi G^2m_i^2m_j^2\ln\Lambda_{ij}
 T_{\alpha\beta}(\boldsymbol u).
 \label{eq:kinetic-kernel-normalization}
\end{equation}
We retain the leading logarithmic term and treat $\ln\Lambda_{ij}$ as
velocity independent in the operator and Gaussian rates below.
The $1/u$ singularity is locally integrable against smooth occupations,
because $\mathrm d^3u/u$ has radial measure $u\,\mathrm du$.

For the self channel, the rate in Eq.~\eqref{eq:bose-transition-rate}
has two equivalent singular regions: small $\boldsymbol q$ and small
$\boldsymbol p'-\boldsymbol p-\boldsymbol q$. Exchanging the identical
outgoing particles maps the second region to the first. Combining
their equal contributions cancels the final-state factor $1/2$;
the direct--exchange interference supplies no additional small-angle
logarithm. Thus Eq.~\eqref{eq:kinetic-kernel-normalization} also applies
to $i=j$. This counting factor is separate from the second-moment
factor $1/2$ in Eq.~\eqref{eq:kinetic-transfer-moment}.

\paragraph{Reciprocal diffusion and response.}
Substituting the evaluated tensor and the occupation bracket into
Eq.~\eqref{eq:landau-before-kernel-evaluation} gives the closed operator
\begin{align}
 C_{ij}(\boldsymbol p)
 ={}&2\pi G^2m_i^2m_j^2\ln\Lambda_{ij}
 \frac{\partial}{\partial p_\alpha}
 \int\frac{\mathrm d^3p'}{(2\pi)^3}
 T_{\alpha\beta}(\boldsymbol u)
 \left[f_j(\boldsymbol p')^2
       \frac{\partial f_i(\boldsymbol p)}{\partial p_\beta}
 \right.
 \left.
       -f_i(\boldsymbol p)^2
        \frac{\partial f_j(\boldsymbol p')}{\partial p'_\beta}
 \right].
 \label{eq:conserving-wave-landau}
\end{align}
The first term smooths gradients of $f_i$. It describes diffusion
driven by interference noise in species $j$, whose strength is
weighted by $f_j^2$. The second term describes the reciprocal
response: fluctuations in species $i$ perturb species $j$, and the
induced gravitational response acts back on $i$. This polarization
friction is weighted by $f_i^2$. Both terms follow from the same
gain-minus-loss expansion and share the same transfer tensor.
Retaining the quadratic occupation terms in the full Bose collision
integral would replace each squared occupation by $f(1+f)$.

\paragraph{Conservation laws.}
The divergence form makes number conservation immediate: integrating
$C_{ij}$ over $\boldsymbol p$ gives a vanishing boundary flux. Thus
each species conserves its own number. To check momentum and energy,
include the reciprocal collision term $C_{ji}$ and use symmetric
cutoffs, $\ln\Lambda_{ij}=\ln\Lambda_{ji}$. Under
$(i,\boldsymbol p)\leftrightarrow(j,\boldsymbol p')$,
$\mathcal J_{ij,\beta}$ changes sign while $K_{\alpha\beta}$ is
unchanged. Integration by parts then gives equal and opposite
momentum changes.

For kinetic energy the same integration by parts supplies one velocity
from each species. Their difference is $\boldsymbol u$, so the pair sum is
\begin{align}
 &\int\frac{\mathrm d^3p}{(2\pi)^3}\frac{p^2}{2m_i}C_{ij}
 +\int\frac{\mathrm d^3p'}{(2\pi)^3}\frac{p'^2}{2m_j}C_{ji}
 \notag\\
 &\quad=-\int\frac{\mathrm d^3p}{(2\pi)^3}
              \frac{\mathrm d^3p'}{(2\pi)^3}
 u_\alpha K_{\alpha\beta}(\boldsymbol u)
 \mathcal J_{ij,\beta}=0.
 \label{eq:wave-pair-energy-conservation}
\end{align}
The last equality follows from
$u_\alpha T_{\alpha\beta}=0$.
These results hold for arbitrary smooth decaying occupations.
Individual species can exchange energy, and self scattering can
increase the occupation near zero momentum while redistributing
energy to other modes. Transversality holds for each pair's relative
velocity; integration over different bath velocities still permits
diffusion in the speed of a test mode.

\paragraph{Initial growth for Gaussian occupations.}
We now specialize the derived operator to the initial state, using
the velocities of the two species consistently:
\begin{equation}
 \begin{gathered}
 \boldsymbol p=m_i\boldsymbol v,\qquad
 \boldsymbol p'=m_j\boldsymbol v',\qquad
 \boldsymbol u=\boldsymbol v-\boldsymbol v',\\
 \frac{\partial}{\partial p_\alpha}
 =\frac1{m_i}\frac{\partial}{\partial v_\alpha},\qquad
 \frac{\partial}{\partial p'_\alpha}
 =\frac1{m_j}\frac{\partial}{\partial v'_\alpha},\qquad
 \mathrm d^3p'=m_j^3\mathrm d^3v'.
 \end{gathered}
 \label{eq:kinetic-velocity-change}
\end{equation}
As in Eq.~\eqref{eq:kinetic-occupation}, $f_i(\boldsymbol v,t)$
denotes the dimensionless occupation at $\boldsymbol p=m_i\boldsymbol v$,
and $f_j(\boldsymbol v',t)$ the occupation at
$\boldsymbol p'=m_j\boldsymbol v'$. The Jacobian belongs to the
integration measure. The initial Gaussians are
\begin{align}
 f_i(\boldsymbol v,0)&=f_i(0)e^{-v^2/(2\sigma_i^2)},\qquad
 f_j(\boldsymbol v',0)=f_j(0)e^{-(v')^2/(2\sigma_j^2)},
 \notag\\
 f_i(0)&=\frac{(2\pi)^{3/2}n_i}{m_i^3\sigma_i^3},\qquad
 f_j(0)=\frac{(2\pi)^{3/2}n_j}{m_j^3\sigma_j^3}.
 \label{eq:kinetic-initial-gaussian}
\end{align}
Here $v=|\boldsymbol v|$ and $v'=|\boldsymbol v'|$;
$f_i(0)$ and $f_j(0)$ are the initial central occupations.
The one-dimensional velocity dispersions $\sigma_i$ and $\sigma_j$
may differ until the final specialization. The rate to be
calculated is the initial fractional change of the central occupation,
\begin{equation}
 \Gamma_{i\leftarrow j}
 \equiv\left.\frac{\partial_t f_i(\boldsymbol 0,t)|_j}
                       {f_i(\boldsymbol 0,t)}\right|_{t=0}
 =\frac{C_{ij}(\boldsymbol 0,0)}{f_i(0)},
 \qquad \Gamma_i=\sum_j\Gamma_{i\leftarrow j}.
 \label{eq:kinetic-origin-rate-definition}
\end{equation}
All occupations and densities in the following rate formulas are
evaluated initially.

Applying Eq.~\eqref{eq:kinetic-velocity-change} to
Eq.~\eqref{eq:conserving-wave-landau} gives the velocity-space
operator, with $C_{ij}(\boldsymbol v)\equiv C_{ij}(m_i\boldsymbol v)$:
\begin{align}
 C_{ij}(\boldsymbol v)
 ={}&\frac{G^2\ln\Lambda_{ij}}{4\pi^2}
 \frac{\partial}{\partial v_\alpha}
 \int\mathrm d^3v'\,T_{\alpha\beta}(\boldsymbol v-\boldsymbol v')
  \notag\\[-0.3ex]
 &\hspace{10em}
\times \left[m_j^5f_j(\boldsymbol v')^2
       \frac{\partial f_i(\boldsymbol v)}{\partial v_\beta}
 \right.
 \left.
       -m_im_j^4f_i(\boldsymbol v)^2
        \frac{\partial f_j(\boldsymbol v')}{\partial v'_\beta}
 \right].
 \label{eq:conserving-wave-velocity}
\end{align}
The two terms can now be evaluated separately at the origin, where
\begin{equation}
 \partial_{v_\alpha}f_i(0)=0,
 \qquad
 \partial_{v_\alpha}\partial_{v_\beta}f_i(0)
 =-\frac{\delta_{\alpha\beta}}{\sigma_i^2}f_i(0).
 \label{eq:gaussian-origin-derivatives}
\end{equation}

At the Gaussian's center, its slope is zero but its curvature is
nonzero. Diffusion changes the central occupation through that
curvature. In the diffusion term of
Eq.~\eqref{eq:conserving-wave-velocity}, the derivative acting on
$T_{\alpha\beta}$ gives zero at $\boldsymbol v=0$ because it is
multiplied by $\boldsymbol\nabla f_i(0)=0$. The derivative acting on
$\partial_{v_\beta}f_i$ survives. This second derivative contracts
$T_{\alpha\beta}$ to its trace, $\operatorname{Tr}T=2/u$.
The required integral is
\begin{align}
 \operatorname{Tr}\int\mathrm d^3v'\,
 T(-\boldsymbol v')f_j(\boldsymbol v')^2
 &=8\pi f_j(0)^2\int_0^\infty
       v' e^{-(v')^2/\sigma_j^2}\mathrm d v'
 \notag\\
 &=4\pi\sigma_j^2f_j(0)^2.
 \label{eq:wave-diffusion-integral}
\end{align}
Multiplying by the Hessian factor $-f_i(0)/\sigma_i^2$ and the diffusion
coefficient in Eq.~\eqref{eq:conserving-wave-velocity} gives a negative
central growth contribution: diffusion spreads occupation away from
the initial Gaussian maximum.

For the response term, the derivative acting on $f_i^2$ gives zero
at $\boldsymbol v=0$. The derivative acting on $T_{\alpha\beta}$
survives. Differentiating $T_{\alpha\beta}$ gives
\begin{equation}
 \frac{\partial T_{\alpha\beta}(\boldsymbol u)}{\partial v_\alpha}
 =-\frac{2u_\beta}{u^3}.
 \label{eq:wave-response-vector}
\end{equation}
Setting $\boldsymbol v=0$ gives $\boldsymbol u=-\boldsymbol v'$.
The Gaussian bath satisfies
\begin{equation*}
 \frac{\partial f_j(\boldsymbol v')}{\partial v'_\beta}
 =-\frac{v'_\beta}{\sigma_j^2}f_j(\boldsymbol v').
\end{equation*}
This bath gradient is evaluated over all $\boldsymbol v'$.
Setting the target velocity to zero does not make it vanish.
Multiplying and integrating gives
\begin{align}
 \int\mathrm d^3v'\,
 \left.
 \frac{\partial T_{\alpha\beta}(\boldsymbol v-\boldsymbol v')}
      {\partial v_\alpha}
 \right|_{\boldsymbol v=0}
 \frac{\partial f_j(\boldsymbol v')}{\partial v'_\beta}
 &=-\frac{2}{\sigma_j^2}
 \int\mathrm d^3v'\,\frac{f_j(\boldsymbol v')}{v'}
 \notag\\
 &=-\frac{8\pi f_j(0)}{\sigma_j^2}
 \int_0^\infty v'e^{-(v')^2/(2\sigma_j^2)}\,\mathrm d v'
 \notag\\
 &=-8\pi f_j(0).
 \label{eq:wave-friction-integral}
\end{align}
The minus sign in the response term of
Eq.~\eqref{eq:conserving-wave-velocity} then gives a positive central
growth contribution.

Dividing both collision contributions by $f_i(0)$, as required by
Eq.~\eqref{eq:kinetic-origin-rate-definition}, gives
\begin{align}
 \Gamma^{\rm diff}_{i\leftarrow j}
 &=-\frac{G^2\ln\Lambda_{ij}}{\pi}
       m_j^5 f_j(0)^2\frac{\sigma_j^2}{\sigma_i^2},
 \notag\\
 \Gamma^{\rm fr}_{i\leftarrow j}
 &=\frac{2G^2\ln\Lambda_{ij}}{\pi}
       m_im_j^4 f_i(0)f_j(0).
 \label{eq:wave-origin-contributions}
\end{align}
The response retains one factor of the target occupation $f_i(0)$
after this division. The relative numerical coefficients follow from
the trace integral for diffusion and the divergence integral for
response. The narrower Gaussian in the diffusion integral follows
from $f_j^2$; its width alone does not determine the response term.

Adding the two contributions and substituting the Gaussian
normalizations in Eq.~\eqref{eq:kinetic-initial-gaussian} gives
\begin{equation}
 \Gamma_{i\leftarrow j}
 =\frac{8\pi^2G^2\ln\Lambda_{ij}}{\sigma_i^3\sigma_j^3}
 \left[\frac{2m_jn_in_j}{m_i^2}
       -\frac{n_j^2}{m_j}\frac{\sigma_i}{\sigma_j}\right].
 \label{eq:kinetic-gaussian-rate}
\end{equation}
For common $\sigma$ and $\ln\Lambda$, the self channel contributes
$8\pi^2G^2\ln\Lambda\,n_i^2/(m_i\sigma^6)$.
Adding the self-condensation rate gives the total rate
\begin{equation}
 \Gamma_i=\frac{8\pi^2G^2\ln\Lambda}{\sigma^6}
 \left[\frac{n_i^2}{m_i}
       +\frac{2m_jn_in_j}{m_i^2}
       -\frac{n_j^2}{m_j}\right],\qquad j\ne i.
 \label{eq:kinetic-total-rate}
\end{equation}
This directly evaluated initial rate agrees with
Ref.~\cite{Jain2023}, Eq.~(6). A positive $\Gamma_i$ describes the
initial accumulation of occupation near zero momentum; a negative
rate describes its initial depletion. These are local redistribution
rates before a sizable soliton forms, and therefore serve as useful indicators of possible delays in soliton formation. The absolute formation time scale requires numerical calibration, which gives a change of the rate by $\mathcal O(1)$.

\section{Simulation details}
\label{app:simulation-details}

\subsection{Simulation specifications and measured endpoints}
\label{app:simulation-specs}

\paragraph{Notation and benchmarks}
The mass-normalized fields obey
\begin{equation}
  i\partial_t\psi_i=
  \left(-\frac{\nabla^2}{2m_i}+m_i\Phi\right)\psi_i,
  \qquad
  \nabla^2\Phi=4\pi G\sum_i\bigl(|\psi_i|^2-\bar\rho_i\bigr),
  \qquad \rho_i=|\psi_i|^2.
  \label{eq:simulation-sp}
\end{equation}
The cubic domain is periodic. We choose the gravitational potential to have zero spatial average over the periodic box. The choice of this constant should not affect the physics yet it affects the interpretation of the soliton-halo relation as discussed in \cite{Blum2025}.

To distinguish physical quantities from numerical variables, we use
the physical species-1 mass $m_1$ and the initial physical
one-dimensional dispersion $\sigma$, both shared by all cases, as
conversion scales. Every rescaled quantity carries a
tilde. In particular,
\begin{equation}
  \begin{aligned}
    \tilde{\boldsymbol x}&=m_1\sigma\boldsymbol x,
    &\qquad \tilde t&=m_1\sigma^2t,\\
    \tilde m_i&=\frac{m_i}{m_1},
    &\qquad \tilde\psi_i&=
    \frac{\sqrt{4\pi G}}{m_1\sigma^2}\psi_i.
  \end{aligned}
  \label{eq:simulation-rescaling}
\end{equation}
Table~\ref{tab:simulation-unit-conversion} gives the inverse
conversion, including the density and integrated-mass normalizations.
Here $\sigma_i$ denotes a physical component dispersion, while
$\sigma$ remains the common initial reference dispersion.

\begin{table}[tbp]
  \centering
  \begin{tabular}{ll}
    \hline
    Physical quantity & Conversion from its dimensionless value \\
    \hline
    Positions and lengths &
    $\boldsymbol x=\tilde{\boldsymbol x}/(m_1\sigma)$,
    \quad $(L,r,\lambda)=(\tilde L,\tilde r,\tilde\lambda)/(m_1\sigma)$ \\
    Times and inverse rates &
    $(t,\tau,\Gamma_i^{-1})=(\tilde t,\tilde\tau,
    \tilde\Gamma_i^{-1})/(m_1\sigma^2)$ \\
    Particle masses & $m_i=m_1\tilde m_i$ \\
    Velocities and dispersions &
    $\boldsymbol v=\sigma\tilde{\boldsymbol v}$,
    \quad $\sigma_i=\sigma\tilde\sigma_i$ \\
    Wave numbers and momenta &
    $\boldsymbol k=m_1\sigma\tilde{\boldsymbol k}$,
    \quad $\boldsymbol p=m_1\sigma\tilde{\boldsymbol p}$ \\
    Potential per unit mass & $\Phi=\sigma^2\tilde\Phi$ \\
    Mass-normalized fields &
    $\psi_i=(m_1\sigma^2/\sqrt{4\pi G})\tilde\psi_i$ \\
    Mass densities & $\rho_i=[m_1^2\sigma^4/(4\pi G)]\tilde\rho_i$ \\
    Integrated masses & $M=[\sigma/(4\pi Gm_1)]\tilde M$ \\
    Integrated energies & $E=[\sigma^3/(4\pi Gm_1)]\tilde E$ \\
    Rates & $\Gamma_i=m_1\sigma^2\tilde\Gamma_i$,
    \quad $\widehat{\Gamma}_i=m_1\sigma^2\widehat{\tilde{\Gamma}}_i$ \\
    \hline
  \end{tabular}
  \caption{Physical conversions in natural units, $\hbar=c=1$.
  The untilded $m_1$ and $\sigma$ are physical reference scales;
  tilded quantities are dimensionless. The same length and time
  conversions apply to grid spacings, timesteps, apertures, and
  detection times. Integrated mass $M$ differs from the boson mass
  $m_i$; $E$ is the total field energy, rather than a mean energy
  per particle. Both include the density normalization.
  Ratios of times or rates are unchanged by this conversion.}
  \label{tab:simulation-unit-conversion}
\end{table}

The length unit $1/(m_1\sigma)$ is the reduced de Broglie length;
the full wavelength of species 1 is $2\pi/(m_1\sigma)$.
For illustration, take $m_1=10^{-22}\,\mathrm{eV}$ and a physical
initial dispersion of $100\,\mathrm{km\,s^{-1}}$, corresponding to
$\sigma=3.34\times10^{-4}$ in natural units. One dimensionless length,
time, density, and integrated-mass unit corresponds to
$0.192\,\mathrm{kpc}$, $1.87\,\mathrm{Myr}$,
$5.03\,M_\odot\,\mathrm{pc^{-3}}$, and
$3.55\times10^7\,M_\odot$, respectively. Other choices follow
directly from Table~\ref{tab:simulation-unit-conversion}; no physical
mass or velocity normalization is imposed by the numerical experiment.

In the rescaled variables Eq.~\eqref{eq:simulation-sp} becomes
\begin{equation}
  \begin{aligned}
    i\partial_{\tilde t}\tilde\psi_i&=
    \left(-\frac{\tilde\nabla^2}{2\tilde m_i}
    +\tilde m_i\tilde\Phi\right)\tilde\psi_i,\\
    \tilde\nabla^2\tilde\Phi&=
    \sum_i\bigl(|\tilde\psi_i|^2-\bar{\tilde\rho}_i\bigr),
    \qquad \tilde\rho_i=|\tilde\psi_i|^2,
  \end{aligned}
  \label{eq:simulation-sp-rescaled}
\end{equation}
where $\tilde\nabla$ differentiates with respect to
$\tilde{\boldsymbol x}$ and
$\tilde M_{{\rm tot},i}=\int\mathrm d^3\tilde x\,\tilde\rho_i$.
Here $\tilde M_{{\rm tot},i}$ is the total mass of species $i$ in the
box; $\tilde M_{{\rm enc},i}(<\tilde r)$ denotes its measured mass
inside a radius $\tilde r$ about the selected density peak. These
integrated masses are distinct from the effective granule mass $M_i$.
Thus $\tilde m_1=\tilde\sigma=1$
and the gravitational coefficient in the dimensionless Poisson
equation is unity. The reference density is
$\tilde\rho_{\rm ref}=\sqrt{0.0036/\ln31}\simeq0.0324$.
Its physical value is
$\rho_{\rm ref}=[m_1^2\sigma^4/(4\pi G)]\tilde\rho_{\rm ref}$.
At the illustrative physical scales above,
$\rho_{\rm ref}\simeq0.163\,M_\odot\,\mathrm{pc^{-3}}$.
Table~\ref{tab:simulation-cases} specifies the cases.

\paragraph{Initial conditions and numerical evolution}
Each populated species starts with fixed Gaussian Fourier moduli and
independent uniform phases,
\begin{equation}
  \widehat{\tilde\psi}_i(\tilde{\boldsymbol k})\propto
  \exp\!\left[-\frac{\tilde k^2}
  {4\tilde m_i^2\tilde\sigma^2}\right]
  e^{i\theta_{i,\boldsymbol n}},
  \qquad \tilde{\boldsymbol k}=\frac{2\pi}{\tilde L}\boldsymbol n,
  \quad \boldsymbol n\in\mathbb Z^3.
\end{equation}
The hat denotes a Fourier coefficient of the rescaled field.
The fields are normalized to their specified mean rescaled mass densities.
For each case, we run six simulations with independent draws of the
initial phases, labeled $j=0,\ldots,5$. Corresponding realizations are
matched across cases at each signed Fourier index; the two species
within a realization have independent phases.

The baseline uses $\tilde L=24$, $N^3=128^3$ cells,
$\Delta\tilde x=0.1875$, and integration timestep
$\Delta\tilde t=0.0125$. Density profiles and other diagnostics are
recorded every $\delta\tilde t=0.8$, or 64 baseline integration steps.
Spatial and temporal resolution tests are described in
Section~\ref{app:simulation-configuration}, and box-size tests in
Section~\ref{app:simulation-box}.
Evolution uses an independent NumPy/SciPy implementation of a Fourier
spectral Poisson solve and second-order kick--drift--kick splitting in
double precision.  We cross-check the implementation against
\textsc{Jaxion}~\cite{Mocz2026Jaxion}, using identical initial fields
and timesteps.
In short two-species evolutions on $32^3$ and $64^3$ grids through
$\tilde t=1$, the maximum relative complex-field difference is
$3.66\times10^{-15}$, consistent with double-precision roundoff.

\paragraph{Soliton formation criteria}
We apply the six detection requirements in
Section~\ref{sec:simulation-evidence} to each realization separately,
using its unsmoothed diagnostics. Here we specify the profile
measurement and the dynamical timescale used in those requirements.

For each species, we construct spherical density shells about its own
instantaneous density maximum, using periodic distances. The outer
radius of the sampled region is $\tilde L/4$, equal to six length
units at baseline. This aperture defines the radial data available
for the profile and background estimate; the fit uses a smaller,
adaptively selected inner region.
We fit the profile in Eq.~\eqref{eq:simulation-profile-fit} by
minimizing equally weighted squared differences between the logarithms
of the measured and modeled shell densities. The modeled density
includes the constant background. The central excess density
$\tilde\rho_{c,i}$, core radius $\tilde r_{c,i}$, and background
$\tilde\rho_{{\rm bg},i}$ are fitted independently.

After fitting, we test the isolated-soliton normalization. At the
fitted radius and particle mass, the isolated-soliton prediction is
\begin{equation}
  \tilde\rho_{c,i}^{\rm isolated}
  =\frac{1.31^4}{\tilde m_i^2\tilde r_{c,i}^4},
  \label{eq:simulation-density-ratio}
\end{equation}
The ratio, $\frac{\tilde\rho_{c,i}}{\tilde\rho_{c,i}^{\rm isolated}}$, is the soliton density ratio used in
Section~\ref{sec:simulation-evidence}. It is approximately unity for
an isolated ground-state soliton and is evaluated after the fit;
the density--radius relation is not imposed on the fitted parameters.

The persistence requirement tests whether the fitted profile survives
for several internal dynamical times, helping reject short-lived
interference peaks. We estimate this timescale from the species' own
measured mass inside its fitted core radius, including the background:
\begin{equation}
  \tilde\tau_{{\rm cross},i}=
  \left[\frac{4\pi\tilde r_{c,i}^3}
  {\tilde M_{{\rm enc},i}(<\tilde r_{c,i})}\right]^{1/2}.
  \label{eq:simulation-dynamical-time}
\end{equation}
Its physical form is $[r_{c,i}^3/(G M_{{\rm enc},i}(<r_{c,i}))]^{1/2}$; the
factor $4\pi$ follows from Table~\ref{tab:simulation-unit-conversion}.
This timescale describes the species' response to its own gravity.
To measure persistence, we count how many internal dynamical times
elapse while the other profile and tracking criteria remain satisfied.
The dynamical time can change as the core evolves, so we estimate it at
each recorded output. Between two consecutive outputs, we divide
the elapsed time by the larger of the two estimates and add this
fraction to the count. If a profile or tracking criterion fails,
we reset the count to zero. We apply the required counts and minimum
durations specified in Section~\ref{sec:simulation-evidence}.

\paragraph{Growth diagnostics and smoothing}
The six requirements above determine the formation time of each
individual realization from its unsmoothed outputs. To follow the
buildup before those requirements are completed,
Figure~\ref{fig:simulation-growth} also shows each species' peak
density, fitted profile mass, soliton density ratio, and core radius
in grid cells, measured around its global density maximum. Available
fitted quantities remain in these histories even when the profile
has not yet passed the formation criteria.

For these growth curves, we first smooth each realization over a
centered window of width $\Delta\tilde t=32$, requiring all 41
samples. At each age shared by all six realizations, we then average
their smoothed values with equal weights. Requiring complete windows
makes the curves end $\Delta\tilde t=16$ before the raw observation
endpoint.

\paragraph{Variation among realizations and uncertainty}
The six choices of initial phases provide six independent
realizations of each case. Outputs at successive times follow the
same evolving field: they trace its growth but do not increase the
number of independent realizations. The shaded bands in
Figure~\ref{fig:simulation-growth} show how much the six smoothed
histories differ, using their mean plus or minus one sample standard
deviation, with variance denominator $6-1$. These bands describe
variation among runs, rather than uncertainty in the mean.

For the uncertainty on a mean formation time, we draw six phase
indices with replacement and average the corresponding six individual
formation times. For a ratio of means, we use the same indices in both
cases to preserve their phase pairing~\cite{Renneby2018}.
We evaluate all $6^6=46{,}656$ equally likely draws by weighting the 462
distinct sets of phase counts by their multiplicities. The central
$68\%$ and $95\%$ intervals are the 16th--84th and 2.5th--97.5th
percentile ranges, respectively.

For Figure~\ref{fig:simulation-delay}, we plot out the mean formation time and intervals in dimensionless simulation time.
For the uncertainty on $\kappa$, we divide P1's resampled means by its
analytic inverse rate $\tilde\Gamma_{1,\mathrm{P1}}^{-1}$, obtaining
$[3.09,3.26]$ at $68\%$ and $[3.00,3.34]$ at $95\%$.
The calibrated rates in Figure~\ref{fig:simulation-delay} and
Section~\ref{sec:application} use the central value of $\kappa$.

These intervals describe uncertainty from having only six initial-phase
realizations. They do not measure errors from the grid spacing,
timestep, or box size, which are held fixed in this comparison.
Instead, we examine spatial and temporal resolution in
Section~\ref{app:simulation-configuration} and box size in
Section~\ref{app:simulation-box}.

\subsection{Simulation runs and measured outcomes}
\label{app:simulation-runs}
\suppressfloats[t]

The physical comparison uses the mixtures P1 and P2, the full-density
single-species control B0, and the reduced-density control P3.
Each case has six initial-phase realizations, giving 24 runs.
B0 also supplies the baseline for the spatial-resolution tests B1,
timestep tests B2, and box-size tests B3, which add 36 runs. Table~\ref{tab:simulation-run-inventory}
lists these 60 runs, counting the six shared B0 baseline
runs only once.

\begin{table}[htbp]
  \centering
  \begingroup
  \footnotesize
  \setlength{\tabcolsep}{3pt}
  \begin{tabular}{llccrrrr}
    \hline
    Runs & Case &
    $(\bar\rho_1,\bar\rho_2)/\rho_{\rm ref}$ &
    $(\tilde m_1,\tilde m_2)$ &
    $N^3$ & $\tilde L$ & $\Delta\tilde t$ & $\tilde t_{\rm end}$ \\
    \hline
    \multicolumn{8}{l}{Baseline} \\
    $19$--$24$ & B0 & $(1,0)$ & $(1,\text{---})$ & $128^3$ & $24$ & $0.0125$ & $2401.6$ \\
    \hline
    \multicolumn{8}{l}{Physical cases} \\
    $1$--$6$   & P1 & \cellcolor{blue!8}$(0.8,0.2)$ & \cellcolor{blue!8}$(1,0.8)$ & $128^3$ & $24$ & $0.0125$ & $2928.8$ \\
    $73$--$78$ & P2 & \cellcolor{blue!8}$(0.8,0.2)$ & \cellcolor{blue!8}$(1,0.66)$ & $128^3$ & $24$ & $0.0125$ & $3365.6$ \\
    $25$--$30$ & P3 & \cellcolor{blue!8}$(0.8,0)$ & \cellcolor{blue!8}$(1,\text{---})$ & $128^3$ & $24$ & $0.0125$ & $3752.0$ \\
    \hline
    \multicolumn{8}{l}{Numerical tests} \\
    \shortstack{$37$--$39$\\$55$--$57$} & B1 & $(1,0)$ & $(1,\text{---})$ & \cellcolor{green!9}$96^3$ & $24$ & $0.0125$ & $2401.6$ \\
    \shortstack{$40$--$42$\\$58$--$60$} & B1 & $(1,0)$ & $(1,\text{---})$ & \cellcolor{green!9}$160^3$ & $24$ & $0.0125$ & $2401.6$ \\
    \shortstack{$43$--$45$\\$61$--$63$} & B2 & $(1,0)$ & $(1,\text{---})$ & $128^3$ & $24$ & \cellcolor{orange!14}$0.025$ & $2401.6$ \\
    \shortstack{$46$--$48$\\$64$--$66$} & B2 & $(1,0)$ & $(1,\text{---})$ & $128^3$ & $24$ & \cellcolor{orange!14}$0.00625$ & $2401.6$ \\
    \shortstack{$49$--$51$\\$67$--$69$} & B3 & $(1,0)$ & $(1,\text{---})$ & \cellcolor{violet!10}$112^3$ & \cellcolor{violet!10}$21$ & $0.0125$ & $2401.6$ \\
    \shortstack{$52$--$54$\\$70$--$72$} & B3 & $(1,0)$ & $(1,\text{---})$ & \cellcolor{violet!10}$144^3$ & \cellcolor{violet!10}$27$ & $0.0125$ & $2401.6$ \\
    \hline
  \end{tabular}
  \endgroup
  \caption{Simulation runs used in this work, retaining the run
  identifiers of the simulation design. Blue shading marks the
  density and mass inputs of the physical comparisons; green,
  orange, and purple shading mark the varied inputs of the grid,
  timestep, and box-size tests, respectively. Box-size tests vary
  $N$ with $\tilde L$ at fixed cell width. Parameter pairs list
  species 1 followed by species 2; a dash denotes an absent species.
  Density ratios are relative to the same reference density in every
  row. All cases use the common species-1 mass $m_1$ and initial
  dispersion $\sigma$ for rescaling, as defined in
  Eq.~\eqref{eq:simulation-rescaling}.
  Each physical-case range corresponds to phase indices $j=0,\ldots,5$
  in ascending order. In each row for the numerical tests, the first range gives
  $j=0,1,2$ and the second gives $j=3,4,5$. Cell widths follow
  $\Delta\tilde x=\tilde L/N$. All runs have diagnostic cadence
  $\delta\tilde t=0.8$; checkpoints are scheduled every eight units
  of rescaled time. P3's listed endpoint is the original common
  endpoint. Run 29 was subsequently continued to $\tilde t=3866.4$.}
  \label{tab:simulation-run-inventory}
\end{table}

Phase $j$ uses the indexed Fourier seeds $20261001+2j$ for species 1
and $20261002+2j$ for species 2 when present. Numerical comparisons
pair each alternative with the B0 baseline having the same $j$.
The runs in
Section~\ref{app:simulation-box} use separate run labels.

\paragraph{Run times}
We set the original observation times before assessing whether a
profile forms. For the physical comparison, each case is evolved to
four times the uncalibrated clock $\tilde\Gamma_1^{-1}$, rounded to the
diagnostic cadence. The initial rate follows
Eq.~\eqref{eq:initial-condensation-rate}, with
one common Coulomb logarithm for all channels within a case,
\begin{equation}
  \ln\Lambda=\ln\!\left[\tilde L
  \min_{i:\bar{\tilde\rho}_i>0}(\tilde m_i\tilde\sigma)\right].
  \label{eq:simulation-common-log}
\end{equation}
This is a leading-logarithmic cutoff convention; the fundamental
Fourier wave number remains $2\pi/\tilde L$.
The resulting endpoints are $\tilde t_{\rm end}=2928.8$ for P1,
$3365.6$ for P2, $2401.6$ for B0, and $3752.0$ for P3.
The B1--B3 numerical alternatives use the same $2401.6$ endpoint as
their baseline, so changing the grid, timestep, or volume does not
change the observation duration. All 60 runs reached these targets.
At P3's original endpoint, five runs met the formation criteria.
We continued run 29 from its saved state with the same physical and
numerical parameters until it met all criteria at $\tilde t=3866.4$.
The ensemble diagnostic curves in Figure~\ref{fig:simulation-growth}
use the original shared ages.

\paragraph{Measured outcomes}
Table~\ref{tab:simulation-outcomes} reports the mean species-1
formation times, including the extended P3 realization. The P3 to B0
ratio of the means is $1.59$, with a paired $95\%$ bootstrap interval
of $[1.37,1.86]$.
Species 2 has no qualifying detection in P1 or P2 by their respective
endpoints; this criterion does not exclude a concentration confined
by the companion's potential.

\begin{table}[htbp]
  \centering
  \begin{tabular}{lcrcc}
    \hline
    Case & Detections & $\langle\tilde t_{{\rm form},1}\rangle/10^3$ &
    $\langle\tilde t_{{\rm form},1}\rangle/\langle\tilde t_{{\rm form},1,\mathrm{B0}}\rangle$ &
    $\widehat{\tilde{\Gamma}}_1^{-1}/\widehat{\tilde{\Gamma}}_{1,\mathrm{B0}}^{-1}$ \\
    \hline
    B0 & $6/6$ & $2.02$ & $1$    & $1$ \\
    P1  & $6/6$ & $2.32$ & $1.15$ & $1.22$ \\
    P2 & $6/6$ & $2.65$ & $1.31$ & $1.40$ \\
    P3 & $6/6$ & $3.20$ & $1.59$ & $1.56$ \\
    \hline
  \end{tabular}
  \caption{Species-1 outcomes for the physical comparisons.
  Detection counts and mean formation times use all six criteria
  applied to individual unsmoothed histories. The last two columns
  compare the measured and calibrated formation times with B0.
  The common $\kappa$ cancels in the ratio of calibrated times.}
  \label{tab:simulation-outcomes}
\end{table}

\paragraph{Soliton fit and residuals}
In Figure~\ref{fig:c0-endpoint-profile}, we show the fitting of an isolated soliton in run B0 as a demonstration. It illustrates the radial shape at
the B0 endpoint, $\tilde t=2401.6$. For this demonstration, we average
the six unsmoothed radial profiles with equal weights and fit the
mean. The formation times above instead come from applying the
criteria to each realization's own profile history.

The radial shells have width $\Delta\tilde x$. We plot each shell at
the mean distance of its grid-cell centers from the density peak. We fit
Eq.~\eqref{eq:simulation-profile-fit} using the same logarithmic
loss and equal shell weights as for the individual profiles. The
central density, core radius, and constant background remain free.
The adaptive fit uses 13 shells out to $\tilde r\simeq2.34$.
The plotted model extrapolates beyond the fit selection boundary at
$\tilde r\simeq2.49$.

The density band shows the mean plus or minus one sample standard
deviation of the six raw profiles, with variance denominator $6-1$.
The residual is the natural logarithm of the mean density divided
by the fitted density. Its band applies the same transformation to
the upper and lower density envelopes, so it displays the profile
scatter in residual units.

\subsection{Dependence on spatial and temporal resolution}
\label{app:simulation-configuration}
\suppressfloats[t]

\begin{figure}[p]
  \centering
  \includegraphics[width=0.95\textwidth]{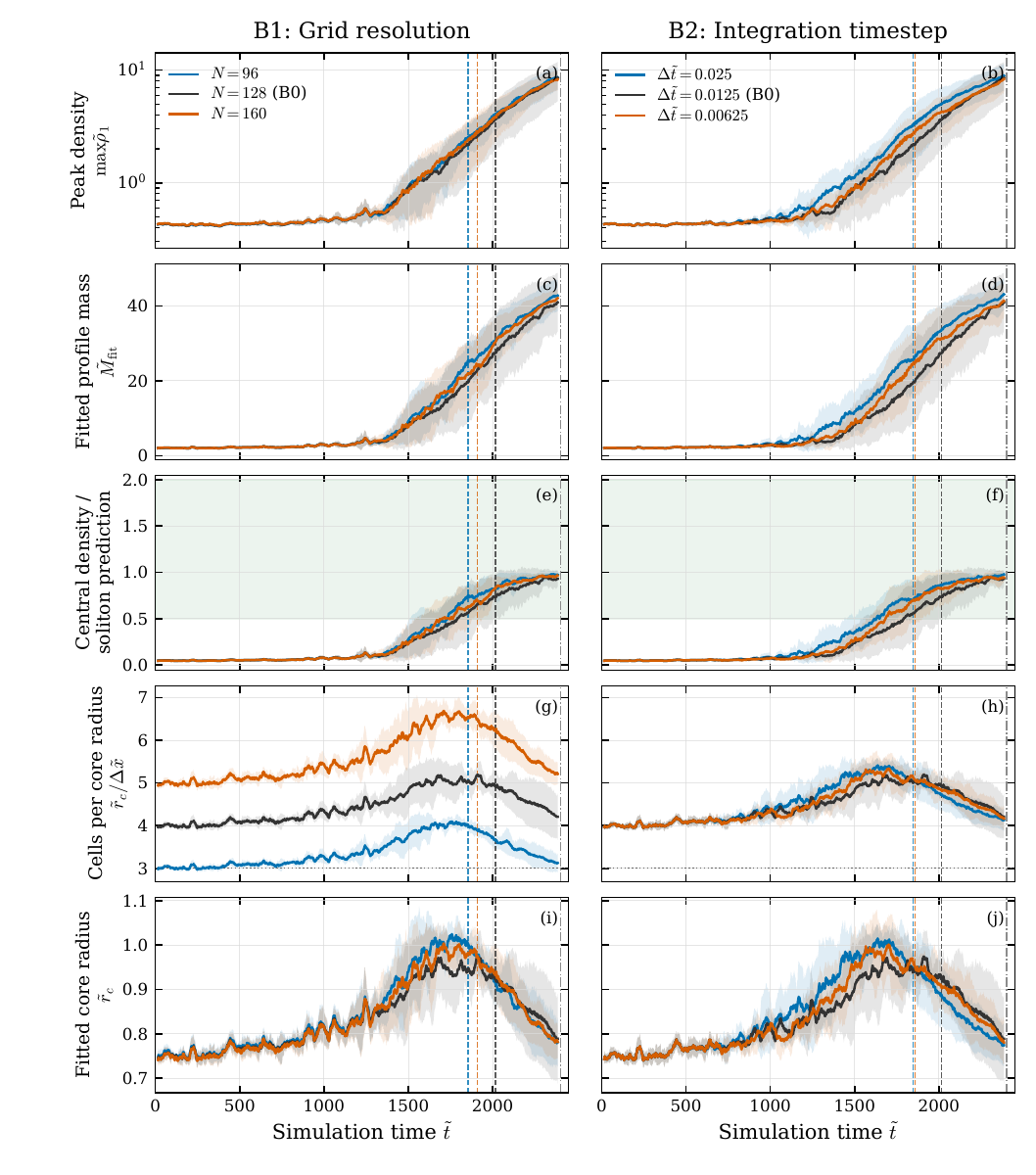}
  \caption{Phase-averaged spatial-resolution tests B1 (left) and timestep
  tests B2 (right), compared with B0 at fixed $\tilde L=24$. The grid comparison
  fixes $\Delta\tilde t=0.0125$; the timestep comparison fixes
  $N=128$. Rows show peak density, fitted profile mass, the soliton
  density ratio, cells per fitted core radius, and fitted core radius.
  Bands show $\pm1$ sample standard deviation of the six smoothed
  phase histories. Dashed vertical lines mark mean unsmoothed
  formation times; the gray dash-dotted line marks the raw observation
  endpoint. The shaded density-ratio range $0.5$--$2$ and dotted
  three-cell line indicate two of the profile detection requirements.}
  \label{fig:simulation-numerical-sensitivity}
\end{figure}

The B1 and B2 families vary the grid spacing and integration timestep,
respectively, relative to B0, keeping the box size fixed at $\tilde L=24$.
Table~\ref{tab:simulation-configuration} lists the settings and mean
formation times. Each setting has six matched realizations, all
starting from fresh initial fields and reaching the same
$\tilde t=2401.6$ endpoint.
Grid comparisons preserve the phases of shared Fourier modes;
the finer grid adds its own high-frequency modes. Timestep comparisons
use identical initial fields and matching output times.

Figure~\ref{fig:simulation-numerical-sensitivity} shows the
phase-averaged growth histories for these spatial and temporal
resolution tests. Each curve averages all six phase histories after a centered
$\Delta\tilde t=32$ smoothing window, with bands showing one sample
standard deviation across phases. Means use only the exact ages
shared by all 18 runs in a comparison. Complete smoothing windows
end at $\tilde t=2385.6$, before the raw observation endpoint
$\tilde t=2401.6$. The matching-color dashed lines mark the means of
the six individual formation times measured from unsmoothed
diagnostics; they are not detections made from the mean curves.

\begin{table}[tbp]
  \centering
  \begingroup
  \small
  \setlength{\tabcolsep}{4pt}
  \begin{tabular}{lcccccc}
    \hline
    & \multicolumn{3}{c}{B1: spatial resolution} & \multicolumn{3}{c}{B2: temporal resolution} \\
    \cline{2-4}\cline{5-7}
    & $N^3=96^3$ & $N^3=128^3$ & $N^3=160^3$
    & $\Delta\tilde t=0.025$ & $\Delta\tilde t=0.0125$ & $\Delta\tilde t=0.00625$ \\
    \hline
    $\langle\tilde t_{{\rm form},1}\rangle/10^3$ & $1.854$ & $2.02$ & $1.91$
    & $1.846$ & $2.02$ & $1.86$ \\
    \hline
  \end{tabular}
  \endgroup
  \caption{Mean formation times for the B1 spatial-resolution and B2 timestep
  tests, including their shared B0 baseline. All runs fix $\tilde L=24$. Spatial resolution tests fix
  $\Delta\tilde t=0.0125$; temporal resolution tests fix $N^3=128^3$.
  Means include all six individually verified detections and use
  unsmoothed diagnostics.}
  \label{tab:simulation-configuration}
\end{table}

For each phase we compare the alternative detection time with its
baseline partner before averaging. The mean fractional change at
$160^3$ is $-5.01\%$, with an exploratory $95\%$ interval
$[-11.5\%,1.52\%]$. Halving the timestep gives $-7.44\%$, with
$[-16.8\%,1.92\%]$. These are paired Student intervals with five
degrees of freedom and assume approximately normal independent phase
differences. Therefore, we conclude that at the chosen step size, the error introduced due to the discretization is much below the spreading due to the statistical uncertainty in the initial phase. This can be seen in Fig.~\ref{fig:simulation-numerical-sensitivity}.

\subsection{Dependence on box size}
\label{app:simulation-box}

As the box size determines the truncation of the long wavelength modes, we expect the result to depend on the box size. In a realistic setup, the box should correspond to the inner part of a DM halo within which the relaxation is fast enough so the particles can contribute to the soliton formation. However, as we focus primarily on the relative effects of the interspecies diffusion and dynamical friction, we perform the simulation in a box with homogeneous density initial condition as an approximation. Further, we set the box size below the Jeans scale to avoid the halo collapse. This can better isolate the effects we study.
Similarly, box-size dependence is also observed in Jain et al.~\cite{Jain2023}: doubling the box accelerates halo formation through
Jeans instability, followed by soliton formation within the halo. Nevertheless, let us verify how the box size affects the soliton formation.

\begin{figure}[p]
  \centering
  \includegraphics[width=0.66\textwidth]{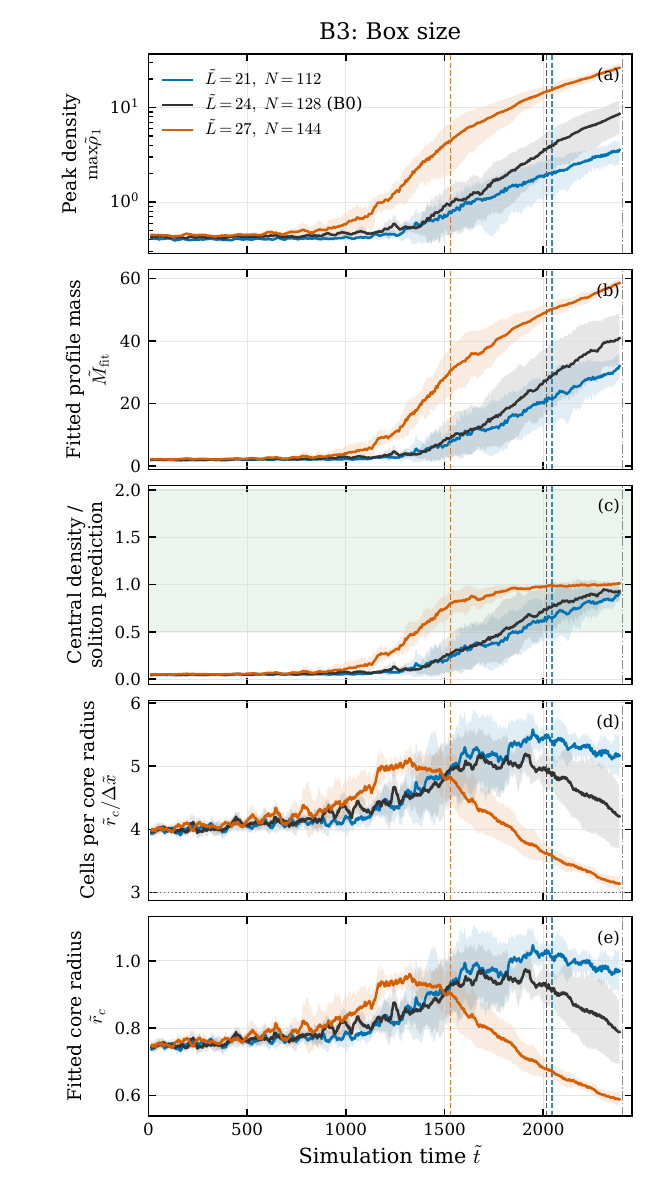}
  \caption{Phase-averaged B3 box-size tests, including B0, for
  $(\tilde L,N)=(21,112),(24,128),(27,144)$ at fixed cell width
  $\Delta\tilde x=0.1875$ and timestep $\Delta\tilde t=0.0125$.
  Bands show $\pm1$ sample standard deviation of the six smoothed
  phase histories. Dashed vertical lines mark mean unsmoothed
  formation times; the gray dash-dotted line marks the raw observation
  endpoint. The shaded density-ratio range $0.5$--$2$ and dotted
  three-cell line indicate two of the profile detection requirements.
  Histories and formation markers use density profiles measured out to
  $\tilde L/4$ from the density peak. The separate comparison using
  $\tilde r<5.25$ is discussed in the text.}
  \label{fig:simulation-box-sensitivity}
\end{figure}

We test the sensitivity of the measured formation time to the
available volume in the B3 family, using B0 as the baseline at
$(\tilde L,N)=(21,112),(24,128),(27,144)$, keeping
$\Delta\tilde x=0.1875$, $\Delta\tilde t=0.0125$,
and the initial mean density and velocity dispersion fixed.
The B3 runs and the interventions below contain only species 1.
All six phase realizations in each box reach
$\tilde t=2401.6$ and pass the primary formation criterion.
Figure~\ref{fig:simulation-box-sensitivity} shows the corresponding
growth histories. Each curve averages six phase histories after a
centered $\Delta\tilde t=32$ smoothing window, with bands showing
one sample standard deviation across phases. The means use only
the exact ages shared by all 18 runs, with complete smoothing
windows ending at $\tilde t=2385.6$. Dashed vertical lines mark
the means of the six individual formation times from unsmoothed
diagnostics.

Profile growth occurs earlier in the largest box. The mean verification times are
$(2.04,2.02,1.53)\times10^3$, with sample standard deviations
$199$, $204$, and $111$, respectively.
Every $\tilde L=27$ realization is detected earlier than its
$\tilde L=24$ partner. The mean paired fractional change is
$-23.9\%$, with an exploratory $95\%$ Student interval
$[-28.5\%,-19.2\%]$. As in the resolution tests, this paired
interval uses five degrees of freedom and assumes approximately
normal independent phase differences.

We further check whether it comes
from changing the soliton detection criteria. We measure the density
profile out to a distance $\tilde L/4$ from the density peak, so the
sampled region grows with the box.
Refitting all three volumes within the same aperture
$\tilde r<5.25$ allows a comparison with a fixed measurement range.
We apply the same separate screen to the original and fixed-aperture
fits: the profile-quality,
three-cell resolution, contrast, and soliton-normalization cuts must
hold with peak continuity between consecutive outputs for at least
$\Delta\tilde t=10$, in place of the crossing-time persistence
requirements of the primary detector. We perform a further investigation on its cause.

With the fixed aperture, the mean verification times are
$(1.88,1.86,1.45)\times10^3$. The mean detection time remains
$22.1\%$ shorter at $\tilde L=27$ than at $\tilde L=24$.
Thus the aperture change does not account for the timing shift.
Therefore, we find that the dependence on the box size is larger than the statistical fluctuations.

\paragraph{Possible origins of the volume dependence.}
These periodic, mean-subtracted simulations describe a local bath
without a resolved surrounding halo. Increasing $\tilde L$ changes
both its longest gravitational wavelengths and its total mass,
$\bar{\tilde\rho}_1\tilde L^3$. Longer gravitational modes may build
an extended overdensity that promotes local condensation.
Alternatively, a core of a given mass consumes a larger fraction of
a smaller reservoir, where depletion and changes in the remaining
velocity distribution may impede subsequent growth.
These effects can coexist. They are not captured by changing the
Coulomb logarithm alone: holding the bath properties fixed, the
kinetic estimate gives $\ln24/\ln27\simeq0.964$ for the time ratio.
This gives a $3.57\%$ advance, compared with the measured $23.9\%$.

\paragraph{The contribution of long-wavelength gravity.}
Even with the same Fourier phases, the initial fields differ because
the mode wavelengths change with the box size.
To examine the two explanations, we use
interventions in the preselected phases $j=3,4,5$, following the
initial observation in $j=0,1,2$.
The most direct test changes the long gravitational forces while
holding the reservoir fixed. Starting from the ordinary
$\tilde L=27$ initial fields, we set the \textit{potential modes} to zero for
\begin{equation}
  0<|\tilde{\boldsymbol k}|<\frac{2\pi}{24}
  \label{eq:simulation-force-cutoff}
\end{equation}
throughout the evolution. This removes the gravitational-potential
modes along the three box axes whose wavelength equals the box size,
$\tilde L=27$; the initial wavefunction, density fluctuations, total mass, volume, and timestep
are kept unchanged. The intervention changes the gravitational
Hamiltonian, rather than removing the corresponding initial density
modes.

Table~\ref{tab:simulation-force-cutoff} compares the filtered and
ordinary trajectories using the same aperture $\tilde r<5.25$ and
the ten-time-unit profile screen defined above. Removing these
forces delays detection in all three pairs, with measured delays
of $542.4$--$1112.8$ time units. This
establishes a contribution from the extra long
gravitational forces at fixed initial density field and reservoir
mass.

\begin{table}[tbp]
  \centering
  \begin{tabular}{crrr}
    \hline
    Phase $j$ & Ordinary $\tilde t_{{\rm det},1}$ &
    Filtered $\tilde t_{{\rm det},1}$ & Delay \\
    \hline
    $3$ & $1383.2$ & $1925.6$ & $542.4$ \\
    $4$ & $1436.8$ & $2549.6$ & $1112.8$ \\
    $5$ & $1421.6$ & $2412.8$ & $991.2$ \\
    \hline
  \end{tabular}
  \caption{Effect of removing the extra long gravitational modes in
  the $\tilde L=27$ controls. Detection times use the common-aperture,
  ten-time-unit profile screen.
  Delay is the filtered detection time minus the ordinary detection time.}
  \label{tab:simulation-force-cutoff}
\end{table}

Two additional diagnostics support the environmental explanation.
Before any measured profile detection, at $\tilde t=1029.375$,
the six-phase mean RMS density contrast after Gaussian smoothing
with width $4$ is $0.0833$ at $\tilde L=24$ and $0.124$ at
$\tilde L=27$. The larger box already has stronger extended
concentration. Its surroundings are not generally colder at this
age: the dispersions in peak-centered shells
$4\leq\tilde r<5.25$ are $0.977$ and $0.992$, respectively.

We also probe the gravitational response before profile detection.
At $\tilde t=800$, opposite weak sinusoidal phase kicks are applied
to copies of each field, leaving its initial density unchanged.
The kicks act at the fundamental wavelength and have the same
added velocity amplitude, $0.001(2\pi/24)$, in both boxes.
Half the difference of the resulting complex density-mode
amplitudes isolates the response to first order from their common
evolving background. We compare its time-series norm over
$\Delta\tilde t=64$ with the passive response evolved in the same
unperturbed, time-dependent potential, where the perturbation
does not source additional gravity. We compute the ratio of the
self-consistent response norm to the passive response norm for each
direction, then average the three ratios within each phase.
These averages range from $1.88$ to $2.54$ at $\tilde L=24$ and
from $3.08$ to $3.72$ at $\tilde L=27$.
Responses normalized by the imposed velocity amplitude agree
between full- and half-amplitude tests to $6.22\times10^{-6}$ in
relative norm. Self-gravity therefore amplifies the response more in
the larger box. This finite-time response supports the long-mode interpretation;
it is neither an instability growth rate nor a prediction of the
formation time.

\paragraph{Core growth and reservoir feedback.}
To separate growth from the wait for a core to appear, we insert
the same resolved isolated seed of mass $\tilde M_{s,1}=30$ into
$\tilde L=24$ and $27$ baths. Both boxes use the force cutoff in
Eq.~\eqref{eq:simulation-force-cutoff}, removing the extra potential
modes admitted by the larger box. We first subtract a multiple of the
seed wavefunction from each bath wavefunction:
\begin{equation*}
  \tilde\psi_{\rm bath}\longrightarrow
  \tilde\psi_{\rm bath}
  -\tilde\psi_{\rm seed}
  \frac{(\Delta\tilde x)^3}{\tilde M_{s,1}}
  \sum_{\rm grid}\tilde\psi_{\rm seed}^{*}\tilde\psi_{\rm bath}.
\end{equation*}
Here $\tilde\psi_{\rm bath}$ and $\tilde\psi_{\rm seed}$ are the bath
and seed wavefunctions, and the sum runs over the simulation grid.
This subtraction makes their interference contribution to the total
mass vanish. We then rescale the bath wavefunction to restore its mass
to $\bar{\tilde\rho}_1\tilde L^3$ and add the seed without rescaling
the combined field. Its
initial total mass is therefore $\bar{\tilde\rho}_1\tilde L^3+30$.
Seed-only tests give radius drifts below $5\%$
over $64$ time units under the filtered dynamics.
All six seeded trajectories reach $\Delta\tilde t=400$.
Over the final $32$ time units, the mean fitted profile mass is
larger at $\tilde L=27$ in one phase pair
and smaller in the other two. There is no consistent growth
advantage in the larger box for these three pairs.

The smaller box nevertheless shows stronger exterior depletion and
dispersion changes. Comparing samples with
$30\leq\tilde M_{{\rm fit},1}<35$ within each phase, the mean exterior
density at $\tilde r\geq4$ is
$(0.974$--$0.983)\bar{\tilde\rho}_1$ at $\tilde L=24$, versus
$(0.987$--$0.992)\bar{\tilde\rho}_1$ at $\tilde L=27$.
The exterior dispersion rises from each seeded run's own initial value
by $0.00906$--$0.0161$ in the smaller box, versus $0.00260$--$0.00771$ in
the larger one. These observations are consistent with stronger
feedback in a smaller reservoir.

\clearpage

\bibliographystyle{JHEP}
\bibliography{references}

\end{document}